# An agentic CVD platform for human–AI collaborative investigation of 2D material growth

*Anamika Sen[1], Daniel T. Yimam[1], Asraful Haque[1], Arindam Bala[1], Austin C. Houston[1], Alexander A. Puretzky[1], Christopher M. Rouleau[1], Ivan Vlassiouk[1], Kai Xiao[1*], Sumner B. Harris[1*]*

1. Center for Nanophase Materials Sciences, Oak Ridge National Laboratory, Oak Ridge, Tennessee 37831, United States.

*Correspondence should be addressed to: harrissb@ornl.gov or xiaok@ornl.gov

# ABSTRACT

Human–AI collaboration in materials synthesis requires advanced instrumentation that integrates expert-directed investigation, automated process control, *in situ* diagnostics, and adaptable analysis. Here, we develop an agentic chemical vapor deposition (CVD) platform combining a two-zone reactor, automated temperature and gas-flow control, *in situ* optical microscopy, and Raman spectroscopy. Shared graphical and programmatic interfaces provide human operators and AI agents with access to instrumentation functions and experimental data, while automated recipes and timestamped records link growth conditions with multimodal observations. Three complementary workflows are demonstrated during salt-assisted CVD synthesis of $WS_2$. First, an AI agent develops and executes an image segmentation workflow in response to an expert-defined request, enabling quantitative measurement of coverage and growth kinetics within a selected video interval without task-specific model training. Second, pretrained DINOv3 embeddings, principal component analysis, and clustering screen a complete growth recording to identify candidate visual-state transitions without manually annotated growth states. Third, an expert-directed temperature-resolved Raman and microscopy study tracks precursor transformations preceding detectable $WS_2$ formation, including a feature assigned to $Na_2W_2O_7$. Together, these demonstrations establish an integrated platform for human-AI collaborative studies of 2D material growth. The platform currently combines automated execution and AI-assisted analysis with expert-guided mechanistic interpretation, while providing the synchronized multimodal data needed for future adaptive, agent-guided investigations.

# INTRODUCTION

Chemical vapor deposition (CVD) provides a scalable synthesis route for two-dimensional (2D) materials[1]. Advancing CVD toward increasingly autonomous experimentation requires coordinated synthesis controls, *in situ* diagnostics, and adaptable analysis workflows so that experimental observations can inform subsequent decisions. Recent advances in self-driving laboratories and artificial intelligence (AI) applications for CVD and related data reflect growing interest in using AI to guide experimentation and gain deeper insight into material growth[2, 3]. Automation enables the execution of predefined synthesis recipes, while AI agents based on large language models (LLMs) can translate natural-language objectives into executable procedures, interact with instrument interfaces, and develop analysis methods[4]. Many existing CVD systems rely on isolated, manually operated components that hinder synchronization between synthesis control and *in situ* measurements, complicate reproducibility, and make it difficult to maintain a digital record of experimental actions and measured process conditions. Integrated instrumentation that human experts and AI agents can access through shared interfaces would address these limitations and allow both to contribute to the same experiment.

For 2D transition metal dichalcogenides (TMDs), such instrumentation can support both process development and growth mechanism studies. Nucleation, precursor transport and conversion, surface diffusion, edge attachment, and domain impingement evolve on overlapping time scales and respond jointly to temperature, gas composition, precursor activity, and substrate condition[5]. *In situ* optical microscopy and Raman spectroscopy provide complementary information about transient growth processes: microscopy reveals domain emergence, lateral expansion, and morphological evolution, while Raman spectroscopy probes vibrational signatures associated with precursors, intermediate phases, and reaction products[6,7]. These observations reveal transient behavior that is difficult to reconstruct from *ex situ* characterization. Combined optical microscopy and Raman spectroscopy have identified a $MoO_2$ intermediate associated with $MoS_2$ nucleation and seeding[6]. Optical microscopy studies of $Na_2WO_4$-mediated $WS_2$ growth have linked domain morphology and expansion to molten droplet dynamics, precursor supply, and competition between precursor retention and volatilization[8, 9]. *In situ* imaging has also been used to investigate liquid intermediate pathways in two-dimensional Czochralski growth of $MoS_2$[10]. Complementary electron microscopy studies have resolved molten salt halos governing transport during $WS_2$ growth[11] and the crystallization of initially amorphous $MoS_2$ nuclei[12]. The identity of the salt-derived intermediate remains unclear, however: both $Na_2WO_4$ and $Na_2W_2O_7$ have been implicated in salt-assisted $WS_2$ growth, and it is not established which phase forms or at what temperature relative to sulfurization[9]. Answering such questions calls for time-resolved imaging and spectroscopy integrated with recorded synthesis conditions, so that precursor transformations, nucleation, and crystal growth can be followed as they occur.

In parallel, computational methods have connected growth observations with quantitative analysis and optimization of synthesis procedures. Nikolaev et al. demonstrated autonomous CVD growth of carbon nanotubes by coupling *in situ* Raman measurements with iterative selection of growth conditions to achieve targeted growth rates[13]. Machine learning has also been used to relate the evolution of crystal morphology to CVD growth conditions[14], and Bayesian optimization has been applied to CVD growth of $WS_2$ using photoluminescence as an optimization objective[15]. Related synthesis approaches have used neural networks to optimize graphene growth by thermal decomposition of SiC[16], while autonomous pulsed laser deposition (PLD) has combined *in situ* spectroscopy with automated synthesis, optimization, and large language model (LLM)-assisted hypothesis generation[17, 18]. Multimodal LLM agents have also been used to generate analysis routines and test hypotheses during autonomous thin-film synthesis[19]. Extending such agents to CVD requires an experimental architecture that connects well-defined instrument functions and state readbacks with coordinated experimental records and adaptable analysis workflows, while preserving expert access to the same experimental functions[20]. Detailed analysis also depends on first locating informative intervals in long *in situ* microscopy videos, which can require substantial manual review. Prior work on image clustering of CVD-grown 2D materials[21] and pretrained visual representations[22] motivates unsupervised approaches to this screening task. The practical challenge is therefore to connect experimental control with analysis methods that human experts and AI agents can adapt to the scientific question.

Here, we develop an agentic CVD platform that integrates a two-zone reactor, coordinated gas-flow and temperature control, robotic sample exchange, *in situ* optical microscopy, and Raman/photoluminescence spectroscopy. A Graphical User Interface (GUI) and a Model Context Protocol (MCP)[23] server give expert operators and AI agents shared access to the same instrument controls and experimental data, supporting human-directed and human–AI collaborative workflows. Measured temperature and gas flow trajectories are recorded alongside programmed setpoints and aligned with microscopy acquisition times, allowing observations to be related to the conditions under which they were collected. Using $WS_2$ growth as a case study, we demonstrate three complementary workflows. We show that an AI agent can effectively respond to an expert-defined analysis request to develop and execute an image segmentation workflow needed to quantify lateral growth kinetics of monolayers with no task-specific segmentation model training or fine-tuning required. Unsupervised screening using DINOv3 embeddings, principal component analysis, and k-means clustering identifies a dominant visual transition associated with morphological evolution in a complete $WS_2$ growth recording without requiring an expert-selected time window or manually annotated growth states. In a separate expert-directed experiment, temperature-resolved *in situ* Raman spectroscopy and optical microscopy reveal a precursor transformation, including a Raman feature assigned to $Na_2W_2O_7$, before detectable $WS_2$ formation during NaCl-assisted synthesis. These demonstrations establish an agentic CVD platform for human–AI collaborative investigations of 2D material growth and its underlying mechanisms.

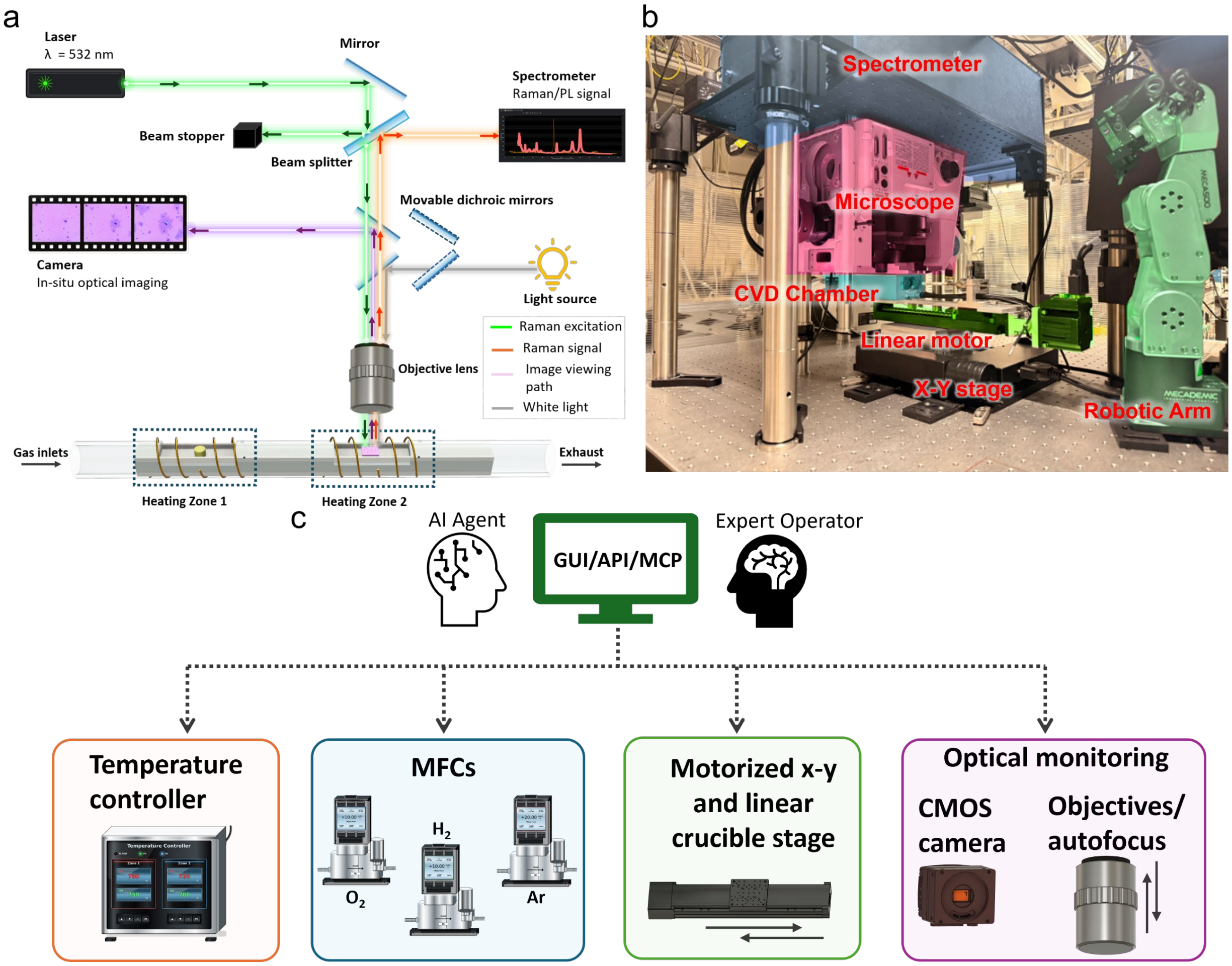

**Figure 1. Instrumentation and automation architecture of the automated CVD platform**. (a) Optical configuration for real-time imaging and *in situ* Raman/PL spectroscopic monitoring during CVD growth. The light collected from the sample passes through dichroic mirrors and is directed to the camera for recording $WS_2$ growth. For spectroscopy, the dichroic mirrors are retracted to focus a 532 nm laser onto the sample through the objective lens, while the Raman signal is collected and directed to the spectrometer. (b) Photograph of the experimental setup showing the spectrometer, microscope, CVD chamber, linear and x-y stages, and robotic arm. (c) Control architecture: expert operators use the GUI and AI agents use MCP tools to access the temperature controller, mass-flow controllers, motorized x-y crucible stage, CMOS camera, and objective/autofocus module. This integrated platform enables synchronized control of growth conditions, optical monitoring, and spectroscopic diagnostics for real-time study of 2D material synthesis.

## RESULTS AND DISCUSSION

### Agent-compatible reactor architecture and multimodal *in situ* diagnostics

Figure 1 shows the hardware and software design used to make the CVD controls automated and accessible to both human experts and AI agents. The automated CVD platform integrates real-time optical monitoring with Raman/PL spectroscopic characterization. Optical access windows in each zone of the furnace enable image capture and video recording throughout the growth process in either zone, while the 532 nm laser-based Raman configuration allows temperature-dependent spectroscopic analysis of structural and chemical evolution. The mini-CVD chamber contains a quartz tube with two heating zones: one for the chalcogen precursor and the other for the growth substrate. Objective lenses ranging from 10x to 50x can be focused through the viewing windows. A robotic arm is included to support repeatable placement of the precursor and substrate, providing a pathway toward automated sample exchange in future fully autonomous experiments (Supplemental Video 1).

Figure 1a illustrates the automated CVD setup integrated with *in situ* optical imaging and Raman spectroscopy. The two-zone flow reactor provides separate thermal control over the precursor and growth regions, while mass-flow controllers define the gas environment and a motorized x-y stage adjusts the substrate position under the microscope objective. Above the growth region, a movable dichroic mirror configuration enables either direct optical imaging or Raman excitation through a co-aligned 532 nm excitation and collection path. This allows both morphology and vibrational response to be monitored from selected areas within the microscope field of view. In imaging mode, light collected from the sample passes through the objective lens and dichroic mirrors and is directed to the camera for real-time image capture and video recording during growth. In spectroscopy mode, the dichroic mirrors are retracted and the excitation laser is introduced through the beam splitter and focused onto the sample, while the Raman-scattered signal is collected through the same objective and routed to the spectrometer for data acquisition.

The actual laboratory implementation of the platform is presented in Figure 1b. In this setup, the Raman/PL module, microscope objectives, CVD chamber, linear motor stage, and robotic arm are integrated to support *in situ* monitoring and automated sample handling during CVD growth. Figure 1c shows a schematic of the graphical user interface/application programming interface (GUI/API)-based control architecture of the automated CVD platform. Temperature control, gas flow, stage motion, camera acquisition, and objective/autofocus control are accessible through two interfaces: a GUI for expert operators and an MCP server that exposes the same instrument functions to AI agents as callable tools. As a result, an expert operator and an AI agent work through the same device-level functions and process information. The language model does not replace the control system; rather, it can plan experiments through these MCP tools and assist with post-growth analysis. This architecture synchronizes synthesis variables with optical and spectroscopic observations, turning the reactor into a mechanism-oriented experimental system in which changes in gas composition, precursor flux, or temperature can be directly related to observed crystal growth.

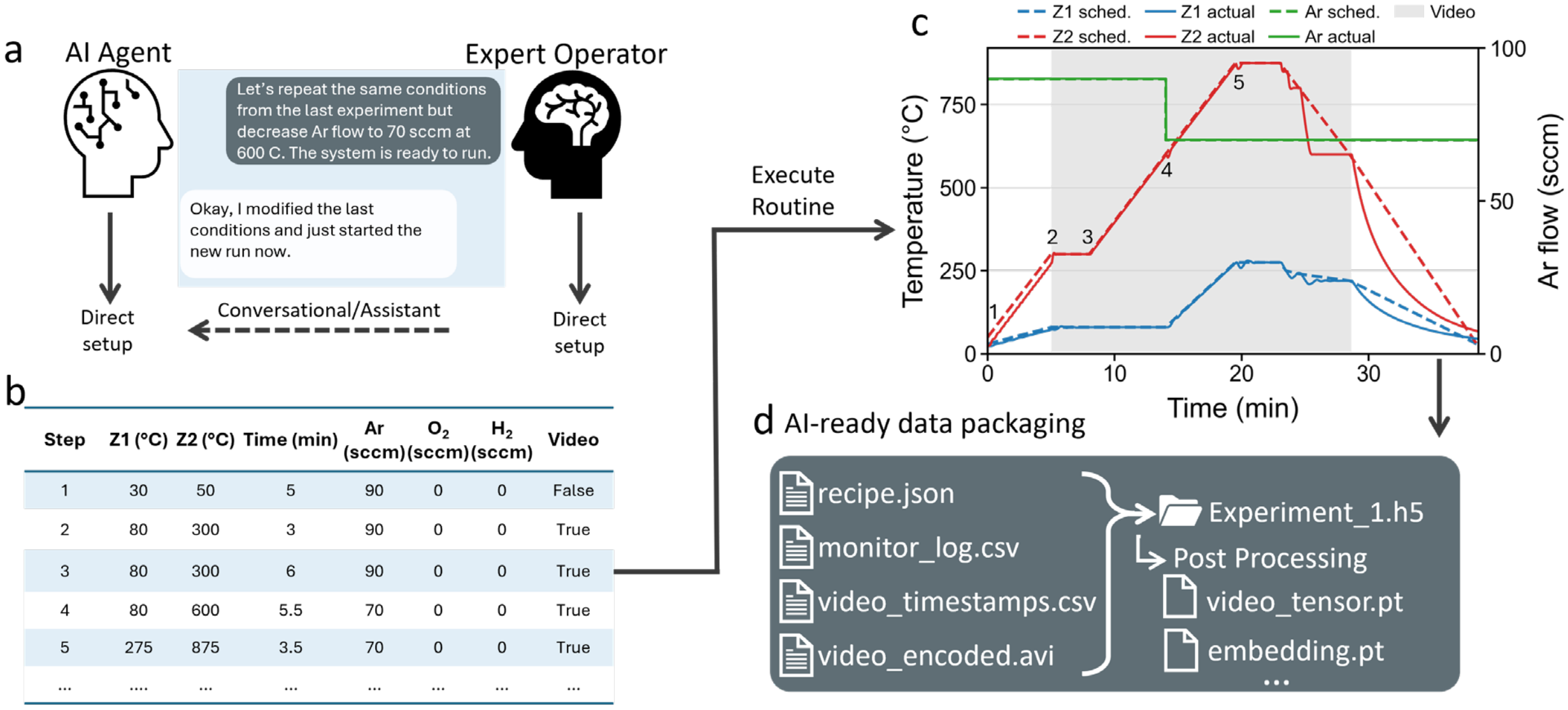

| Step | Z1 (°C) | Z2 (°C) | Time (min) | Ar (sccm) | $O_2$ (sccm) | $H_2$ (sccm) | Video |
| --- | --- | --- | --- | --- | --- | --- | --- |
| 1 | 30 | 50 | 5 | 90 | 0 | 0 | False |
| 2 | 80 | 300 | 3 | 90 | 0 | 0 | True |
| 3 | 80 | 300 | 6 | 90 | 0 | 0 | True |
| 4 | 80 | 600 | 5.5 | 70 | 0 | 0 | True |
| 5 | 275 | 875 | 3.5 | 70 | 0 | 0 | True |
| ... | .... | ... | ... | ... | ... | ... | ... |

**Figure 2. Automated synthesis routine with time-synchronized temperature, gas flow, and video recording.** a) A multistep synthesis “recipe” is defined either manually by human experts via the GUI or by the AI agent directly via MCP. A natural language chat interface can be used in the laboratory to collaboratively design a recipe. b) An example recipe. The recipe coordinates temperature ramp/dwell actions with gas flow rates and video recording. c) The recipe is executed and actual zone temperatures, gas flows, and video frame timestamps are recorded and synchronized in a log file. Recipe steps 1-5 from b) are shown in c for reference. d) Post-growth, the recipe definition, log files, encoded video, and other user-defined metadata are packaged into a HDF5 format and additional post-processing is conducted and stored.

## Automated synthesis routines and AI-ready data pipeline

As illustrated in Figure 2a, we implement an automated recipe-based workflow in which multistep synthesis recipes can be constructed interactively through the GUI or programmatically through the API. The GUI provides an accessible interface for expert-defined operation and direct supervision, while the API supports reproducible headless automation. A locally running AI agent, such as Codex, can access previous experimental data, interpret experimental goals expressed in natural language, and translate them into recipe modifications and MCP tool calls. The resulting recipe coordinates furnace zone temperatures, gas flows, and video acquisition throughout the programmed sequence (Figure 2b). During execution, multithreaded workers keep instrument communication, image acquisition, video recording, and log writing off the GUI thread, allowing these activities to proceed concurrently while maintaining interface responsiveness. There is an additional autofocus worker which constantly adjusts the microscope objective position to keep the sample in focus to account for thermal drift of the crucible. Figure S1 shows a typical objective position adjustment vs time during an experiment. Supplemental Video 2 shows an example of agentic CVD operation, demonstrating how the agent interprets user requests, reads prior data, runs the system, monitors progress, catches errors, and analyzes resulting video data afterwards.

The system records measured zone temperatures and mass-flow rates alongside their corresponding setpoints, system state, and video-frame timestamps (Figure 2c). These observations are time-stamped using a common clock, enabling the asynchronously acquired data streams to be temporally aligned during analysis. Capturing the actual measured process trajectories, rather than retaining only the programmed recipe, preserves real temperature and gas-flow fluctuations that are important for auditing experiments, diagnosing anomalous growth, and assessing reproducibility. Following a successfully completed run, the recipe, process log, frame timestamps, encoded video, and user-defined metadata are automatically consolidated into a hierarchical HDF5 archive (Figure 2d). This machine-readable organization provides a foundation for metadata-based indexing and experiment search, standardized preprocessing, and the subsequent incorporation of derived data products, including image tensors, features, and embeddings, as well as complementary *ex situ* measurements, thereby supporting statistical analysis and AI-model training.

## Agentic analysis of $WS_2$ growth kinetics

A major benefit of an AI agent-integrated experimental platform is the ability to leverage frontier AI intelligence for multimodal data analysis and autonomous analysis code development. In Figure 3, we show the results of an AI agent (Codex, GPT-5.6-sol, high reasoning) prompted to segment a subset of video frames from an *in situ* microscope video to determine the lateral growth rate and area coverage of $WS_2$ growth. The related prompt given to the agent to develop the segmentation code, as well as an abbreviated transcript of the interaction, is given in Supplemental Note S1. Briefly, the agent was prompted to extract video frames in the region of interest, then prompted to suggest the kinds of information that could be extracted from them. The agent generated a list of possible parameters that could be extracted, and the human expert selected the desired items.

For this and the following demonstrations, $WS_2$ was synthesized by conventional salt-assisted CVD growth using a mixed $WO_3$/NaCl precursor, with sulfur supplied from the separate upstream heating zone. The approximately 1749 s growth experiment followed a predefined recipe (Figure S2) that coordinated heating of the substrate zone to 850 °C and the sulfur source to 250 °C with programmed changes in Ar flow rate, as detailed in the Methods section. We played back the video and identified the time range of interest, shown in Supplemental Video 3, during which $WS_2$ growth occurred, and then prompted the agent to focus its analysis on this interval. The agent automatically extracted and inspected video frames and wrote code for a classical segmentation analysis workflow (Figure 3a). In brief, local color, darkness, and saturation criteria were used to identify $WS_2$-associated image contrast, after which morphological filtering and connected-component analysis generated binary masks used to calculate film coverage values. The full details are given in the Methods section. The video segment was subsampled to 30 frames between 960 and 1030 s for analysis and their corresponding micrographs are segmented, as shown in Figures S3 and S4.

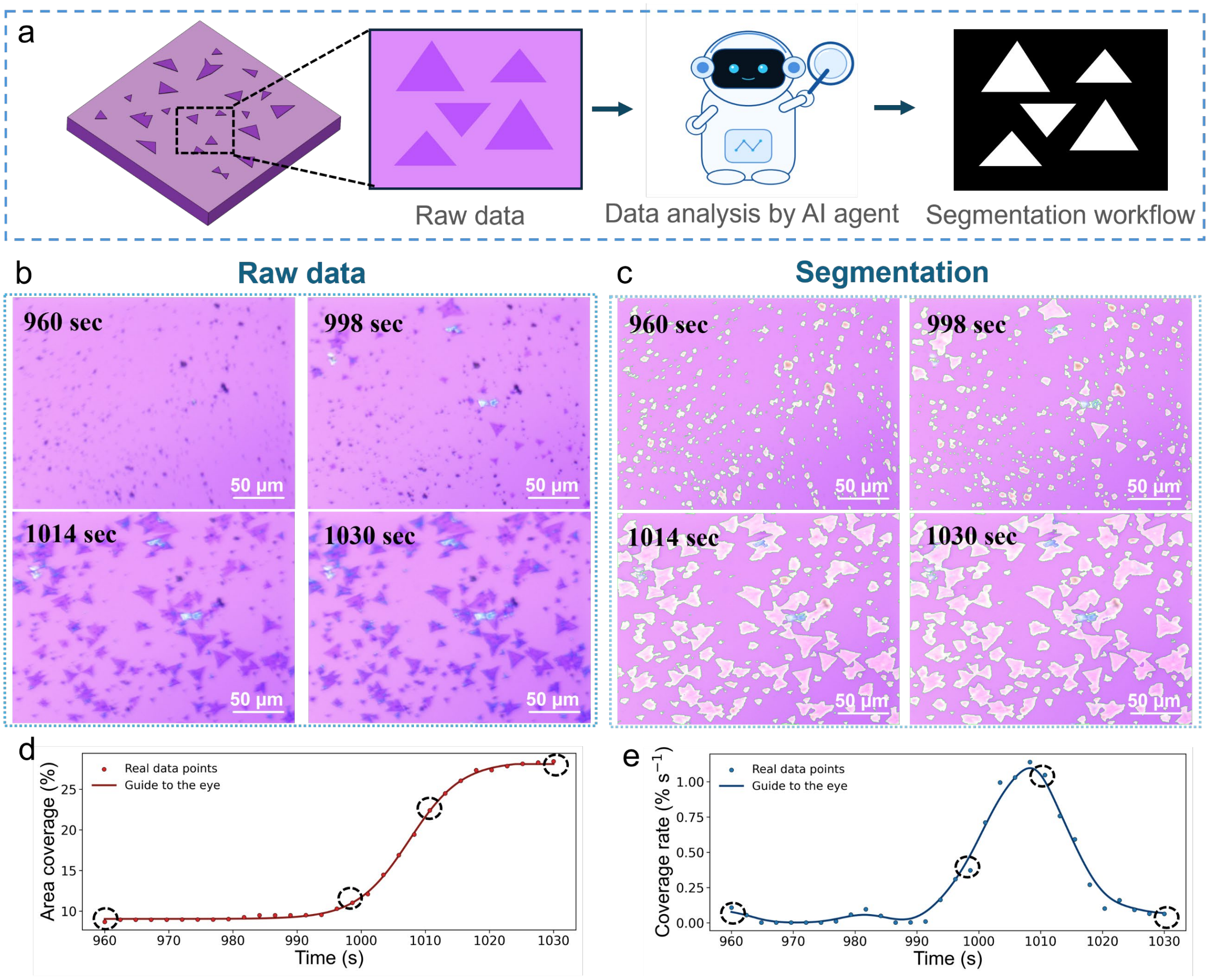

**Figure 3. *In situ* video-based image analysis for quantifying $WS_2$ growth kinetics.** (a) Schematic of the AI-assisted image-analysis workflow, showing the conversion of raw optical images into binary masks for automated growth-metric extraction. (b) Raw *in situ* optical frames collected at different times during growth showing the evolution of $WS_2$ nucleation and lateral growth. (c) Derived segmentation masks identifying $WS_2$ domains from the corresponding optical images. (d) $WS_2$ area coverage extracted from segmented frames as a function of time. (e) Time-dependent $WS_2$ coverage rate, indicating the period of rapid lateral growth.

Figure 3b shows representative frames selected from the *in situ* growth video during the $WS_2$ growth interval, capturing the progression from initial nucleation to lateral domain expansion. The corresponding segmented images are presented in Figure 3c. The segmented coverage fluctuates between 8.1% and 9.5% through approximately 994 s, which is due primarily to the $WO_3$/NaCl precursor particles for which the 960 s image in Figure 3b is representative. Around 998.6 s, the coverage increases to 11.0% due to the formation of $WS_2$ monolayers and rises sigmoidally to 22.4% at 1010.7 s before stabilizing around 28.5% at 1030 s (Figure 3b; dashed circles in Figure 3d). Small precursor particles contribute an approximately constant background to the segmented coverage. Because the coverage rate is obtained by differentiation with respect to time, this background does not contribute to the inferred rate of increase in $WS_2$ coverage. The coverage rate is approximately the lateral growth rate of $WS_2$ monolayers. Because coverage measures projected area, it does not capture vertical growth, such as additional layers forming on existing domains. The coverage rate reaches a maximum of approximately 1.14 % $s^{-1}$ at 1008.3 s before decreasing, as shown in Figure 3e. We note that this extracted rate is an average of all evolving domains in the field of view, rather than the rate of a single domain. The segmentation therefore distinguishes three phenomenological intervals within this experiment: an early period of low net change, rapid growth after approximately 995 s, and stabilization after approximately 1018 s. A concurrent decrease in the number of connected components and increase in their mean area is consistent with domain growth and merging, although component counts are sensitive to the joining of neighboring domains and are less robust than total coverage (Figure S5).

Given the peak coverage rate of $\dot{A}_{max}$ =1.14 % $s^{-1}$, we can estimate a linear growth velocity $v = \dot{A}_{max}/P_{total}$ where $P_{total}$ is the total perimeter of connected components from the segmentation. At the rate maximum, there were 228 components with a mean area of 51.2 $\mu m^2$. Because the exact geometry and active perimeter of each segmented component were not determined, we approximate the normal edge-growth velocity by treating all components as either equivalent circles or equilateral triangles, which gives $v \approx$ 0.09–0.12 $\mu m\ s^{-1}$ (triangle and circle approximations were 0.092 $\mu m\ s^{-1}$ and 0.118 $\mu m\ s^{-1}$, respectively). Because this estimate averages over all 228 segmented components, it represents the ensemble rather than a single domain. This range is comparable to the typical maximum lateral rate of ~0.075 $\mu m\ s^{-1}$ estimated by operando electron microscopy for salt-assisted $WS_2$ growth at 700 °C[11] and is also similar to the reported early $WS_2$ ribbon-width growth rate of 0.092 $\mu m\ s^{-1}$ on quartz[24]. It is lower than the reported velocities of 0.24 $\mu m\ s^{-1}$ for alternate-growth–etching CVD[25] and 0.50 $\mu m\ s^{-1}$ for $K_2WS_4$-mediated CVD[26], and substantially below the 45 $\mu m\ s^{-1}$ achieved using reverse-flow ultrafast CVD[27]. Thus, the velocity estimated here falls within the moderate range reported for substrate-supported conventional and salt-assisted $WS_2$ growth rather than the precursor-rich or ultrafast-growth regime. However, these comparisons should be made cautiously. The cited rates are single values, two of which were derived from the largest or a single large domain[25, 27] and, with the exception of Yang et al.[11], they were estimated *ex situ* by stop-growth experiments or by using total growth time rather than observed directly.

This AI agent-driven analysis is compelling because it does not rely on machine learning vision models which require training or fine-tuning on pre-acquired data. Further, it relegates the code development of the relatively complex analysis pipeline to the agent, reducing the initial development time significantly. In similar fashion, the agent can be prompted for any kind of analysis which allows for rapid human-AI collaborative development of new analysis for new experiments as they arise.

To validate the formation of $WS_2$, *ex situ* Raman spectroscopy was performed using 532 nm excitation. A strong Raman feature was observed near 353 $cm^{-1}$, corresponding to the in-plane $E^1_{2g}$ mode and overlapping with the resonantly enhanced 2LA(M) mode under 532 nm excitation. The first-order out-of-plane $A_{1g}$ mode was observed near 421 $cm^{-1}$, together with several weaker second-order and combination Raman modes characteristic of $WS_2$ (Figure S6)[28].

## Foundation-model embedding for training-free identification of growth states

The segmentation analysis in Figure 3 quantifies $WS_2$ growth within a window (960–1030 s) initially selected by a human expert reviewing the video. Automated analysis of *in situ* CVD microscopy was previously used to study $WS_2$ nucleation and growth kinetics[29], while trained segmentation models have enabled recognition and tracking of individual carbon nanotubes during growth[30]. Those methods need pre-acquired and annotated data. Complementary developments in reflection high-energy electron diffraction (RHEED) during molecular beam epitaxy have demonstrated that PCA and k-means clustering can identify changes in diffraction patterns and growth regimes during oxide and TMD deposition[31-33]. More recently, the RHAAPsody workflow combined pretrained convolutional image features with change-point detection and graph-based analysis to identify transitions in RHEED sequences[34]. In natural-video analysis, clustering of learned frame representations has enabled unsupervised temporal segmentation of complex activities[35], while self-supervised vision transformers and methods such as TokenCut have demonstrated object discovery and segmentation from visual features learned without manual annotations[36, 37]. These precedents motivate using pretrained visual representations to locate intervals of interest in complete CVD microscopy recordings before undertaking detailed quantitative analysis either by humans or AI agents.

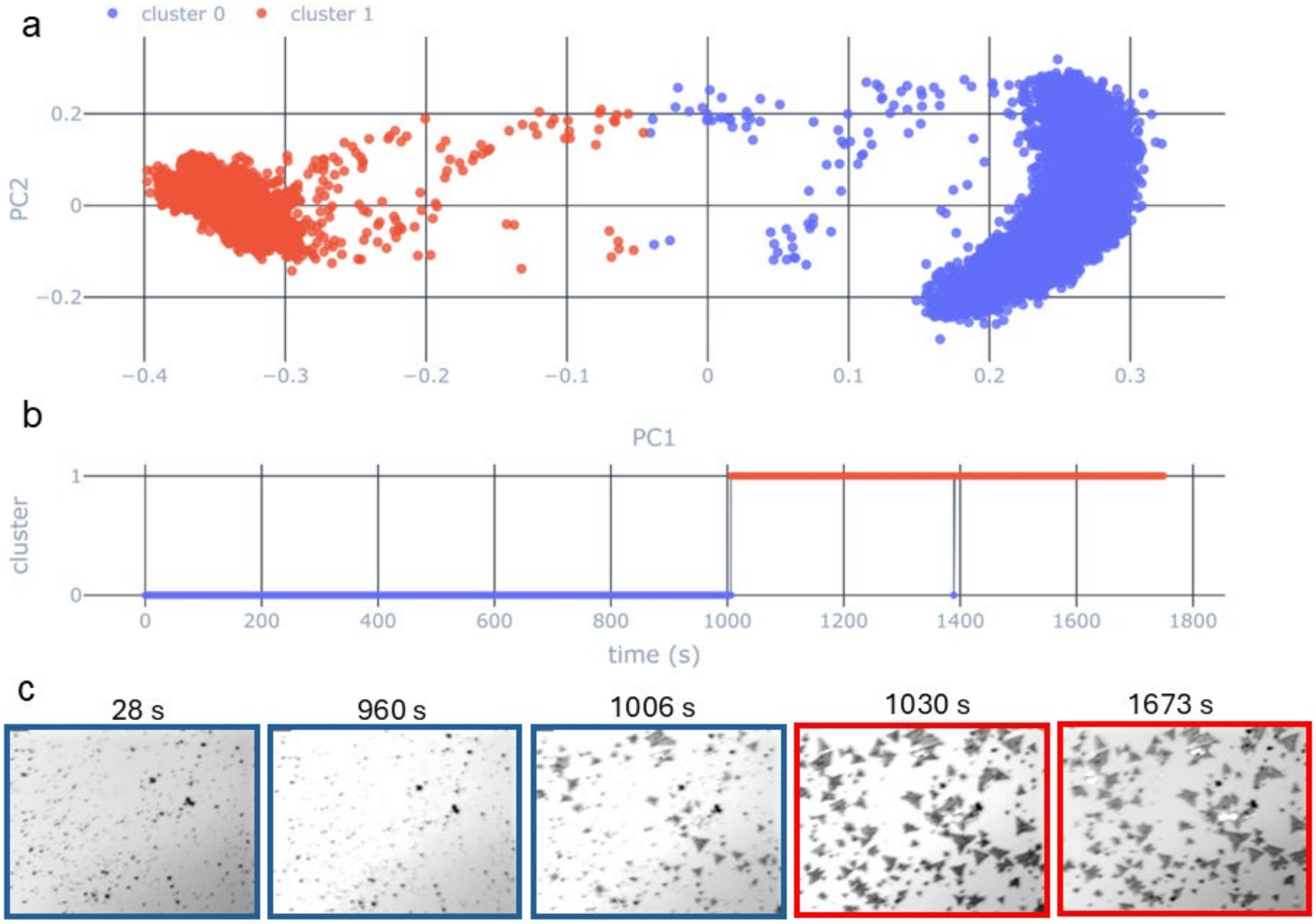

**Figure 4. Unsupervised clustering of *in situ* optical frames during $WS_2$ growth.** (a) DINOv3 embeddings of 6,270 frames projected onto the first two principal components (PC1 and PC2). k-means ($k = 2$, selected by silhouette score) separates the frames into two clusters. (b) Cluster assignment versus time, showing a dominant transition at 1006 s, which coincides with the Zone 2 temperature peak (850 °C). (c) Representative frames labeled with time, border color indicates cluster assignment.

To implement this screening step, we encoded every fourth frame (stride = 4) of the full 1,749 s (29.2 min) video (25,078 frames acquired at 14.33 frames per second), yielding 6,270 frame embeddings, using a pretrained DINOv3 vision transformer[22] (ViT-S/16) without task-specific training or fine-tuning, implemented via our open-source toolkit for *in situ* RHEED analysis[38]. The 384-dimensional frame representations, taken as the mean of the patch tokens, were reduced using PCA (keeping 10 components) and clustered using k-means (Figure 4). PC1 captured 66.1% of the embedding variance, with the two groups separated primarily along this axis (Figure 4a).

Silhouette analysis over $k = 2$-$10$ favored $k = 2$. When mapped onto time, the clusters occupied predominantly contiguous intervals with a dominant transition at 1006 s (Figure 4b).

This transition was identified without manually annotated growth states or selecting a predefined growth window. It falls within the period of rapid lateral growth identified independently by segmentation in Figure 3, following the onset at approximately 995 s and close to the maximum coverage rate at 1008 s. It also coincides with the dwell period where both growth and precursor furnace zones are at their respective setpoints of 850 and 250 °C (Figure S2). Representative frames show an evolution from a surface dominated by precursor particles toward one containing prominent $WS_2$ grains (Figure 4c). The partition was robust to the tested feature-pooling choices: DINOv3 embeddings derived from the class token, the mean of the patch tokens, and their concatenation yielded equivalent cluster assignments for more than 99.7% of frames.

The contribution demonstrated here is unsupervised discovery of visual state transitions in microscopic videos of CVD synthesis with targeted quantitative analysis, reducing the need for manual review or growth-state annotation. Such state maps provide an agent with candidate transition times and corresponding video intervals for follow-up analysis. Because the present analysis is retrospective and groups frames by overall appearance, illumination changes or localized events may complicate interpretation; future work could combine spatially resolved embeddings, online change-point detection, and validation across growth conditions to support real-time feedback.

## Temperature-resolved *in situ* Raman tracking of precursor evolution

Although the platform can automate instrument control, execute predefined growth recipes, and support AI-based analysis workflows, the initiation of all scientifically meaningful experiments still relies on human expertise and curiosity. In this example, we investigate precursor transformations during the salt-assisted $WS_2$ growth using the system’s *in situ* Raman capability. These types of experiments are difficult to automate without prior experience or data, even with AI agents. A human expert is required to initially identify particles of interest and use the automated system to adjust conditions or measurement regions during an experiment.

Several previous studies have investigated the role of salt-derived intermediates in the growth of 2D TMDs, but the identity and evolution of the active intermediate phase remain unclear. Depending on the precursor system and growth conditions, sodium metal oxides with both orthometalate ($Na_2MO_4$) and dimetalate ($Na_2M_2O_7$; M = Mo or W) compositions have been reported or proposed as liquid intermediates. For example, $Na_2MoO_4$ has been associated with liquid-mediated $MoS_2$ growth, whereas *in situ* studies of 2D Czochralski growth identified liquid $Na_2Mo_2O_7$ during $MoS_2$ formation[10, 39]. Similarly, both $Na_2WO_4$ and $Na_2W_2O_7$ have been implicated in salt-assisted $WS_2$ growth, but which phase forms, how these phases interconvert, and which ultimately contributes to sulfurization remain incompletely resolved[9, 40]. Here, temperature-resolved *in situ* Raman spectroscopy is used to directly follow precursor evolution and identify intermediate-phase formation during salt-assisted TMD growth.

Figure 5 follows chemical and morphological transformations of the $WO_3$/NaCl precursor system during $WS_2$ growth using temperature-resolved *in situ* Raman spectroscopy and optical microscopy. The combined measurements allow changes in Raman signatures to be correlated with visible reorganization of the same precursor region during heating. Figure 5a shows stacked Raman spectra collected from 300 to 800 °C. Raman measurements were performed from room temperature to 800 °C; however, no significant optical or spectroscopic changes were observed below 300 °C, so only the 300–800 °C range is shown for clarity. At each selected temperature, the substrate zone was briefly held while a Raman spectrum was acquired. When the substrate zone reached 600 °C, the sulfur source zone was ramped from room temperature to 250 °C such that it reached 250 °C when the substrate zone reached 800 °C. At room temperature, the Raman spectra are mainly dominated by $WO_3$-related vibrational modes. The silicon substrate peak is seen in all spectra (520 $cm^{-1}$ at room temperature). The peaks centered at approximately 804 and 711 $cm^{-1}$ are attributed to the W–O–W stretching vibration modes of $WO_3$[41, 42]. The peaks centered at around 277, and 328 $cm^{-1}$ correspond to O–W–O bending vibration modes, while the peak near 138 $cm^{-1}$ is assigned to lattice vibrations[43]. With increasing temperature, the Raman modes broaden and shift to lower frequency, the usual temperature dependence of the Raman response. At 700 °C, a sudden change occurs, a new peak appears at approximately 941.7 $cm^{-1}$, attributed to $Na_2W_2O_7$, with a concomitant disappearance of $WO_3$.[44] This suggests the formation of a sodium ditungstate intermediate phase before $WS_2$ growth. As the sulfur source was heated and sulfur vapor reached the growth region, the intermediate precursor underwent further transformation. At the highest growth temperature, characteristic $WS_2$ Raman features appeared near ~353 and ~421 $cm^{-1}$, corresponding to the 2LA(M)/$E^1_{2g}$ region and the $A_{1g}$ mode, respectively[45].

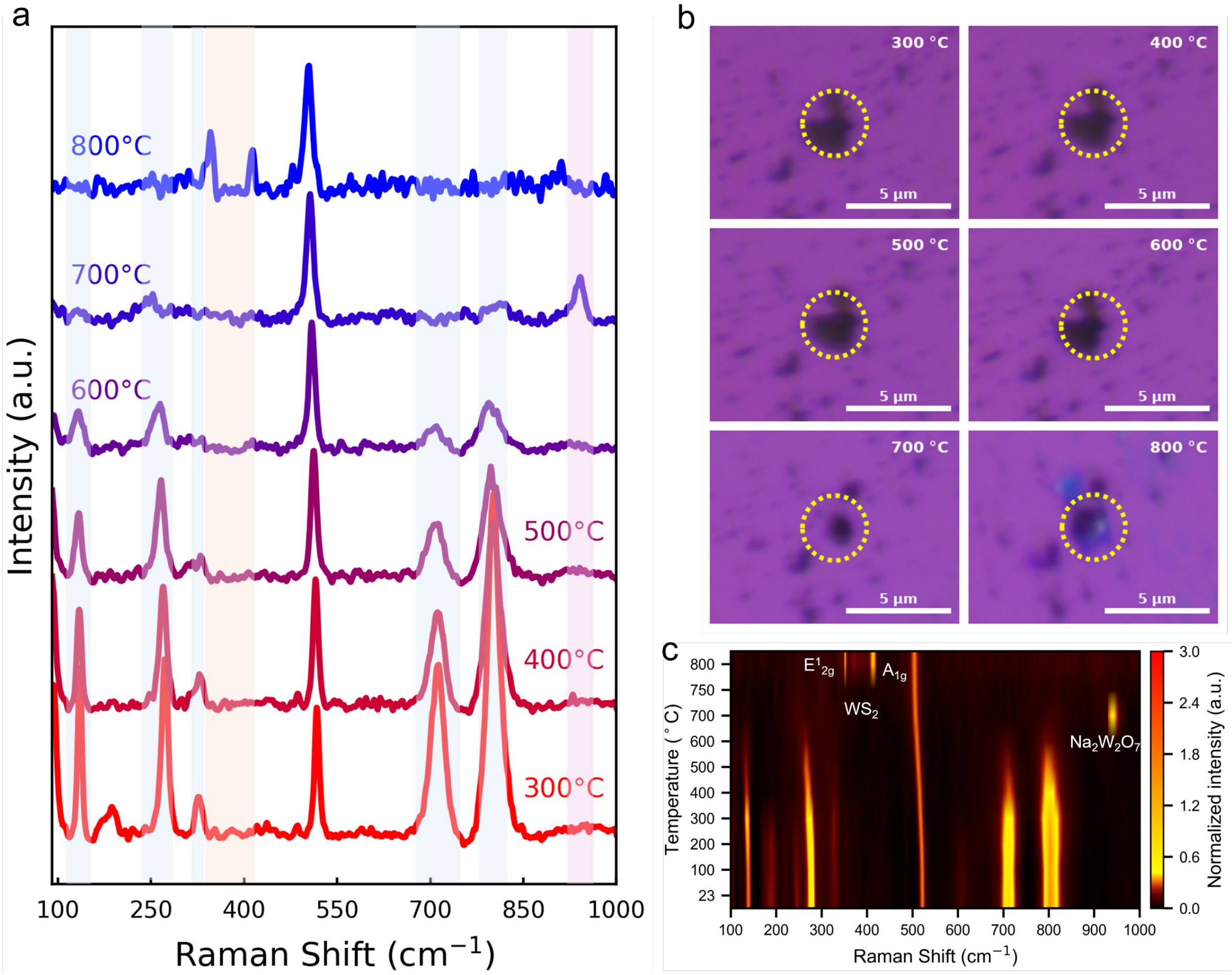

**Figure 5. Temperature-dependent in situ Raman spectra of precursor evolution during CVD growth of $WS_2$.** (a) Raman spectra collected at different temperatures, showing the evolution of precursor-related vibrational features during heating. (b) Corresponding optical micrographs of the Raman probing region at selected temperatures, showing morphological changes around the monitored laser spot. The laser was focused on the circular region marked in each image. (c) Raman intensity map as a function of temperature and Raman shift, highlighting temperature-dependent changes in peak intensity during precursor transformation. Together, the Raman spectra, optical images, and intensity map reveal the evolution of the $WO_3$/NaCl precursor system toward intermediate-phase formation during heating, followed by $WS_2$ growth.

Figure 5b shows optical micrographs collected from the corresponding Raman-probed region. The yellow dashed circles indicate the laser position during spectral acquisition. From room temperature to 600 °C, no major morphological change is observed. At 700 °C, the precursor begins to shrink and change in contrast, coinciding with the appearance of the $Na_2W_2O_7$-related

Raman feature. After sulfur exposure at 800 °C, residual precursor material and newly formed $WS_2$ flakes coexist, followed by rapid growth of $WS_2$ (Figure S7). These observations connect the Raman-detected precursor transformation with the accompanying morphological evolution. Figure 5c presents the Raman intensity map as a function of temperature and Raman shift over the full measurement range from room temperature (23 °C) to 800 °C. From room temperature to 300 °C, the Raman spectra remain largely unchanged, beyond which the $WO_3$-related bands progressively broaden, shift to lower frequency, and decrease in intensity with increasing temperature. The map highlights the progressive weakening of $WO_3$-related bands, the emergence of the $Na_2W_2O_7$-related feature, and the subsequent development of $WS_2$ Raman modes. This temperature-dependent evolution supports a sequence in which the $WO_3$/NaCl precursor undergoes intermediate-phase formation before detectable $WS_2$ formation and $WS_2$ growth. To visualize the precursor transformation more clearly, the normalized intensities of representative Raman modes assigned to $WO_3$, $Na_2W_2O_7$, and $WS_2$ were tracked as a function of temperature (Figure S8).

The Raman and optical measurements reveal distinct temperature-dependent precursor states preceding $WS_2$ formation. Because Raman spectroscopy and optical contrast alone cannot establish the composition of every transient species, the intermediate assignments require comparison with reference spectra or complementary chemical analysis. Nevertheless, the observed transition temperatures provide useful mechanistic markers that can ultimately be used to guide adaptive spectral sampling or agent-directed experiments.

The *in situ* Raman study was entirely human driven, from hypothesis generation to measurement, and highlights the utility of the system’s capability for investigating growth mechanisms. The resulting process and spectroscopic data can provide an example dataset for future automated synthesis and AI agent-guided experiment selection to gain more robust statistics and test repeatability, once the expert has clearly defined the desired workflow.

## CONCLUSION

We have developed an agentic CVD platform that integrates programmable synthesis, *in situ* optical microscopy, Raman spectroscopy, and shared interfaces for human operators and AI agents. Automated recipes coordinate process control and video acquisition, while timestamped experimental records connect observed growth behavior with measured synthesis conditions. This architecture supports reproducible execution of predefined workflows and flexible, expert-directed investigations that combines multimodal measurements with adaptable data analysis.

The $WS_2$ demonstrations illustrate complementary roles for automation, AI, and human expertise. An AI agent develops and executes an image segmentation workflow that converts microscopy observations into coverage measurements and growth rate estimates without task-specific segmentation-model training. Pretrained video embeddings and unsupervised clustering screen a complete growth recording and identify visual-state transition for further analysis. In a separate human-directed study, *in situ* Raman spectroscopy and microscopy track the evolution of the $WO_3$/NaCl precursor and reveal an intermediate phase formation before detectable $WS_2$ formation. This study illustrates the mechanistic information accessible through the integrated platform, while the scientific question, measurement strategy, and interpretation remain expert-guided.

The present work therefore demonstrates automated experimental execution and AI-assisted analysis rather than fully autonomous mechanism discovery. Experts currently formulate scientific questions, select mechanistically informative measurements, and interpret chemical assignments; automation coordinates instrument operation and data recording; AI agents develop analysis procedures and monitor processes and; machine learning models identify candidate transitions in large datasets. These capabilities provide the foundation for a future closed-loop workflow in which an AI agent can use visual-state transitions to trigger adaptive Raman measurements, compare competing intermediate phase assignments, and select follow-up experiments that vary precursor composition, sulfur activity, temperature, or gas flow. Further validation of the proposed intermediate and testing across multiple growth conditions will be necessary before such mechanistic decision can be automated. The platform thus establishes a practical framework for progressively increasing autonomy in human–AI collaborative studies of 2D material growth.

# METHODS

## CVD system details

The hardware components of the agentic CVD system shown in Figure 1 are detailed here. The system was designed around a modified two-zone visual CVD system (Units Technology, MICRO-STS1200). A linear translation stage uses a servomotor (Moog Animatics, SmartMotor) to insert/retract the crucible from the furnace tube and uses a holding force to maintain the gas seal against the tube flange. The furnace and crucible/linear translation stage assembly is affixed to an x-y microscope translation stage (Prior Scientific, Prior ProScan II with H107 Stage 112 mm × 70 mm travel) for precision positioning under the microscope objectives and for translating the whole assembly away from the microscope for sample loading access. A modified inverted microscope (Olympus, IX81) is suspended upside-down above the furnace assembly and is equipped with several super long working distance (WD) objectives (Olympus: SLMPlan N 50x 18 mm WD, SLMPlan 20x 21 mm WD, LMPlanFL N 10x 21 mm WD) on a built-in turret with motorized focus control, motorized filter wheel, and a CMOS camera (ToupTek C3CMOS05100KPA, 5.1 MP) for imaging. The enclosed optics train for Raman/PL spectroscopy is built on a breadboard above the microscope body, allowing light to pass through the microscope body and an opening in the breadboard. For robotic sample transfer, a high-precision six-axis robot arm (Mecademic Industrial Robotics, Meca500) is equipped with an electric parallel gripper (Mecademic Industrial Robotics, MEGP 25LS) which uses custom 3D printed (PLA) mounts and custom metal tweezer-style end-effectors to move samples from the crucible to a nearby sample holding station. Custom software (AutoCVD; see Code Availability) interfaces with the furnace’s two temperature controllers (Yudian) and three mass flow controllers (Alicat, MC series) to automate synchronized temperature and gas-flow recipes. The software also interfaces with the two translation stages, microscope controls, CMOS camera, and robot arm.

## CVD synthesis of $WS_2$

$WS_2$ was synthesized at 850 °C in a two-zone CVD furnace. Prior to growth, highly doped p++ Si substrates with 275 nm $SiO_2$ were sequentially cleaned with acetone, isopropyl alcohol (IPA), and deionized (DI) water. Tungsten trioxide ($WO_3$) (99.8 %, Alfa Aesar) and sodium chloride (NaCl) (Sigma-Aldrich) were mixed at a 5:1 mass ratio and ground thoroughly to obtain a precursor powder. The $WO_3$/NaCl mixture was dispersed onto the cleaned $SiO_2$/Si substrate, which was then placed in a ceramic boat in the downstream growth zone (Zone 2). The chalcogen source was 30 ± 1 mg of sulfur powder (99.5%, Sigma-Aldrich) pressed into a cylindrical pellet approximately 3 mm in diameter and 2 mm thick and placed in the upstream source zone (Zone 1). Both the sulfur source and the $WO_3$/NaCl-coated substrate were positioned at the center of their respective optical access windows.

Before growth, the chamber was purged with 90 sccm Ar for 30 min. Zone 2 was then ramped to 850 °C at a rate of 50 °C /min, while Zone 1 was heated to 250 °C at a rate of 27.5 °C /min, allowing both zones to reach their target temperatures at the same time. When Zone 2 reached approximately 700 °C, the Ar flow rate was reduced from 90 to 70 sccm and maintained at this level through the sulfurization stage. During cooling, the Ar flow rate was increased back to 90 sccm. The detailed temperature profile is shown in Figure S2. The target temperatures were held for 2 min, followed by natural cooling to room temperature under Ar flow.

For *in situ* Raman spectroscopy, $WS_2$ was similarly grown at 800 °C under 90 sccm Ar flow. The temperature ramps of Zone 1 and Zone 2 were programmed such that the sulfur source zone reached 250 °C when the growth zone reached 800 °C, ensuring sulfur delivery at the target growth temperature.

## Video processing and training-free segmentation

Here, we detail the classical segmentation pipeline the AI agent developed to analyze the data in Figure 3, code provided online. Thirty frames were sampled at equally spaced target times from 960 to 1030 s from the original *in situ* microscopy video, and the corresponding source-frame indices and acquisition times were stored. Frames were analyzed without global min–max normalization, histogram equalization, or intensity normalization. Each BGR frame was converted to CIELAB and HSV color spaces, and a 151 × 151-pixel median filter of the CIELAB image was used to estimate the local background. A candidate mask was defined by the intersection of three criteria: the Euclidean CIELAB color-vector difference from the local background was >5.5, the local-background L value minus the pixel L value was >0.6, and HSV saturation was >5. The binary mask was processed by morphological opening with a 2 × 2-pixel kernel and closing with a 3 × 3-pixel kernel. Eight-connected components smaller than 1.0 $\mu m^2$ or having a bounding-box aspect ratio >8 were discarded. Using a calibration, encoded in the software package for the 20x microscope objective, of 9.1631 pixels $\mu m^{-1}$ (0.01191 $\mu m^2$ $pixel^{-1}$), accepted mask pixels were converted to total segmented area, and coverage was calculated as 100 times the accepted mask area divided by the field-of-view area. Component number and area statistics were also recorded. For the supplied Figure 3 data, a nearby source frame within ±60 frames of the nominal first frame (evaluated every two frames) was selected by an objective that targeted an initial coverage rate of 0.1 percentage points s−1 with a penalty for temporal displacement; the selected frame was acquired at 961.03 s and was plotted at 960 s. Before numerical differentiation with NumPy's gradient function, downward fluctuations in raw coverage were replaced by the preceding value plus a minimum increase equivalent to 0.002 percentage points s−1. The fitted line was a logistic fit constrained to be nondecreasing and flat after 1024 s. The displayed rate used three passes of a [0.25, 0.50, 0.25] rolling average, natural cubic-spline interpolation, and an added Gaussian adjustment of amplitude 0.075 percentage points $s^{-1}$ centered at 1009.2 s with a width parameter of 2.2 s. These constrained curves were treated only as visual guides; reported coverage values and mechanistic interpretation were based only on the segmented data points.

### *In situ* Raman spectroscopic characterization

*In situ* Raman spectra were acquired using the custom-built spectroscopy setup shown in Figure 1. The 532 nm excitation (Cobolt Samba, 100 mW maximum, continuous wave) was focused onto the sample with a 50x objective. The laser power on the sample was 10 μW, and the scattered signal was directed to an imaging spectrograph (Teledyne Princeton Instruments, SpectraPro HRS-300 with a PIXIS 400 CCD camera) using a 1800 grooves / mm grating. Raman spectra were recorded with an exposure time of 5 s at different temperatures from room temperature to 800 °C.

## ACKNOWLEDGEMENTS

This work was supported by the U.S. Department of Energy, Office of Science, Basic Energy Sciences, Materials Sciences and Engineering Division. AI analysis methods and automation were developed through a user project at the Center for Nanophase Materials Sciences (CNMS), a U.S. Department of Energy, Office of Science User Facility at Oak Ridge National Laboratory.

## AUTHOR CONTRIBUTIONS

**A.S.**: Investigation (equal); Visualization (lead), Writing—original draft (equal); Writing—review & editing (equal). **D.T.Y.**: Investigation (supporting), **A.H.**: Investigation (supporting). **A.B.**: Investigation (supporting). **A.C.H.**: Software (supporting). **A.A.P.**: Investigation (supporting), Writing—review & editing (supporting), Methodology (supporting). **C.M.R.**: Investigation (supporting), Methodology (supporting), Writing—review & editing (equal). **I.V.**: Investigation (supporting). **K.X.**: Conceptualization (supporting), Writing—original draft (supporting), Writing—review & editing (equal), Funding Acquisition (lead). **S.B.H.**: Conceptualization (lead), Investigation (equal); Methodology (lead), Data Curation (lead), Software (lead), writing— original draft (equal), Writing—review & editing (lead). All authors read and approved the final manuscript.

## CONFLICT OF INTEREST

The authors declare no competing interests.

## DATA AVAILABILITY

The data that support the findings of this study are provided as supplemental videos.

## CODE AVAILABILITY

The instrument control and analysis are available at https://github.com/sumner-harris/AutoCVD.git.

## AI ACKNOWLEDGEMENT

During manuscript preparation, the authors used GPT-6 Astra (OpenAI) and Claude Opus 5.5 (Anthropic) to refine language based on their original text and ideas and to assist with a preliminary assessment of the work in the context of existing literature. The authors reviewed and edited the resulting content.

## REFERENCES

(1) Cai, Z.; Liu, B.; Zou, X.; Cheng, H.-M. Chemical vapor deposition growth and applications of two-dimensional materials and their heterostructures. *Chemical reviews* **2018**, *118* (13), 6091–6133.

(2) Tom, G.; Schmid, S. P.; Baird, S. G.; et al. Self-driving laboratories for chemistry and materials science. *Chemical reviews* **2024**, *124* (16), 9633.

(3) Mannan, M. I.; Mistry, P.; Kansal, V.; Estrada, V.; Leem, J. AI-enabled CVD synthesis, quality control, and autonomous manufacturing of 2D materials. *npj Advanced Manufacturing* **2026**.

(4) Boiko, D. A.; MacKnight, R.; Kline, B.; Gomes, G. Autonomous chemical research with large language models. *Nature* **2023**, *624* (7992), 570–578.

(5) Kim, S. Y.; Kwak, J.; Ciobanu, C. V.; Kwon, S. Y. Recent developments in controlled vapor-phase growth of 2D group 6 transition metal dichalcogenides. *Advanced Materials* **2019**, *31* (20), 1804939.

(6) Xue, H.; Wu, G.; Zhao, B.; Wang, D.; Wu, X.; Hu, Z. High-temperature in situ investigation of chemical vapor deposition to reveal growth mechanisms of monolayer molybdenum disulfide. *ACS Applied Electronic Materials* **2020**, *2* (7), 1925–1933.

(7) Oh, J.; Park, M.; Kang, Y.; Ju, S.-Y. Real-time observation for $MoS_2$ growth kinetics and mechanism promoted by the Na droplet. *ACS nano* **2024**, *18* (29), 19314–19323.

(8) Suzuki, H.; Senda, Y.; Hisama, K.; et al. Inside the Microreactor: In Situ Real-Time Observation of Vapor–Liquid–Solid Growth of Monolayer TMDCs. *Advanced Science* **2026**, *13* (11), e16784.

(9) Li, C.; Liu, Q.; Ji, H.; et al. In Situ Visualization of Precursor Retention and Volatilization in Molten-Salt Chemical Vapor Deposition of $WS_2$. *Nano Letters* **2026**, *26* (34), 11556–11564.

(10) Jiang, H.; Zhang, X.; Chen, K.; et al. Two-dimensional Czochralski growth of single-crystal $MoS_2$. *Nature Materials* **2025**, *24* (2), 188–196.

(11) Yang, J.; Fan, Y.; Mizuta, R.; et al. Operando Scanning Electron Microscopy Study of Support Interactions and Mechanisms of Salt-Assisted $WS_2$ Growth. *Chemistry of Materials* **2025**, *37* (3), 989–1000.

(12) Ye, H.; Wu, C.; Cao, D.; et al. Atomically resolved two-dimensional amorphous nuclei formed during MoS2 chemical vapor deposition. *Science* **2026**, *391* (6785), 622–627.

(13) Nikolaev, P.; Hooper, D.; Webber, F.; et al. Autonomy in materials research: a case study in carbon nanotube growth. *npj Computational Materials* **2016**, *2* (1), 16031.

(14) Zhang, J.; Zhai, T.; Arifurrahman, F.; et al. Toward controlled synthesis of 2D crystals by CVD: learning from the real-time crystal morphology evolutions. *Nano Letters* **2024**, *24* (8), 2465–2472.

(15) Zhang, F.; Tamura, R.; Zeng, F.; Kozawa, D.; Kitaura, R. Bayesian optimization for controlled chemical vapor deposition growth of $WS_2$. *ACS Applied Materials & Interfaces* **2024**, *16* (43), 59109–59115.

(16) Sabattini, L.; Coriolano, A.; Casert, C.; et al. Towards AI-driven autonomous growth of 2D materials based on a graphene case study. *Communications Physics* **2025**, *8* (1), 180.

(17) Harris, S. B.; Biswas, A.; Yun, S. J.; et al. Autonomous synthesis of thin film materials with pulsed laser deposition enabled by in situ spectroscopy and automation. *Small Methods* **2024**, *8* (9), 2301763.

(18) Haque, A.; Yimam, D. T.; Chowdhury, J.; et al. Human-AI collaborative autonomous synthesis with pulsed laser deposition for remote epitaxy. *arXiv preprint arXiv:2511.11558* **2025**.

(19) Takahara, I.; Nishio, K.; Aiba, A.; et al. Hypothesis-Driven Autonomous Materials Synthesis with Multimodal LLM Agents. *arXiv preprint arXiv:2609.18598* **2026**.

(20) Leong, C. J.; Low, K. Y. A.; Recatala-Gomez, J.; et al. An object-oriented framework to enable workflow evolution across materials acceleration platforms. *Matter* **2022**, *5* (10), 3124–3134.

(21) Li, Z.; Lee, J.; Yao, F.; Sun, H. Quantifying the CVD-grown two-dimensional materials via image clustering. *Nanoscale* **2021**, *13* (36), 15324–15333.

(22) Siméoni, O.; Vo, H. V.; Seitzer, M.; et al. DINOv3. *arXiv preprint arXiv:2508.10104* **2025**.

(23) Anthropic. *What is the Model Context Protocol (MCP)?* Model Context Protocol Open Source Project, 2026. https://modelcontextprotocol.io (accessed 10/21/26).

(24) Wang, J.; Luo, Y.; Cai, X.; et al. Multiple Regulation over Growth Direction, Band Structure, and Dimension of Monolayer $WS_2$ by a Quartz Substrate. *Chemistry of Materials* **2020**, *32* (6), 2508–2517.

(25) Xin, X.; Zhang, Y.; Chen, J.; et al. Defect-suppressed submillimeter-scale $WS_2$ single crystals with high photoluminescence quantum yields by alternate-growth-etching CVD. *Materials Horizons* **2022**, *9* (9), 2416–2424.

(26) Zhou, S.; Liu, L.; Cui, S.; Ping, X.; Hu, D.; Jiao, L. Fast growth of large single-crystalline WS2 monolayers via chemical vapor deposition. *Nano Research* **2021**, *14* (6), 1659–1662.

(27) Zhang, Z.; Chen, P.; Yang, X.; et al. Ultrafast growth of large single crystals of monolayer $WS_2$ and $WSe_2$. *National Science Review* **2020**, *7* (4), 737–744.

(28) Liu, H.-L.; Yang, T.; Tatsumi, Y.; et al. Deep-ultraviolet Raman scattering spectroscopy of monolayer $WS_2$. *Scientific reports* **2018**, *8* (1), 11398.

(29) Qiang, X.; Iwamoto, Y.; Watanabe, A. Non-classical nucleation in vapor–liquid–solid growth of monolayer $WS_2$ revealed by in-situ monitoring chemical vapor deposition. *Scientific reports* **2021**, *11*, 22285.

(30) Pimonov, V.; Tahir, S.; Jourdain, V. Deep-learning recognition and tracking of individual nanotubes in low-contrast microscopy videos. *Beilstein Journal of Nanotechnology* **2025**, *16* (1), 1316–1324.

(31) Vasudevan, R. K.; Tselev, A.; Baddorf, A. P.; Kalinin, S. V. Big-data reflection high energy electron diffraction analysis for understanding epitaxial film growth processes. *ACS nano* **2014**, *8* (10), 10899–10908.

(32) Kim, H. J.; Chong, M.; Rhee, T. G.; et al. Machine-learning-assisted analysis of transition metal dichalcogenide thin-film growth. *Nano Convergence* **2023**, *10* (1), 10.

(33) Provence, S. R.; Thapa, S.; Paudel, R.; et al. Machine learning analysis of perovskite oxides grown by molecular beam epitaxy. *Physical Review Materials* **2020**, *4* (8), 083807.

(34) Kaspar, T. C.; Akers, S.; Sprueill, H. W.; et al. Machine-learning-enabled on-the-fly analysis of RHEED patterns during thin film deposition by molecular beam epitaxy. *Journal of Vacuum Science & Technology A* **2025**, *43* (3).

(35) Kukleva, A.; Kuehne, H.; Sener, F.; Gall, J. Unsupervised learning of action classes with continuous temporal embedding. In *Proceedings of the IEEE/CVF Conference on Computer Vision and Pattern Recognition*, 2019; pp 12066–12074.

(36) Caron, M.; Touvron, H.; Misra, I.; et al. Emerging properties in self-supervised vision transformers. In *2021 IEEE/CVF International Conference on Computer Vision (ICCV)*, 2021; IEEE: pp 9630–9640.

(37) Wang, Y.; Shen, X.; Yuan, Y.; et al. TokenCut: Segmenting objects in images and videos with self-supervised transformer and normalized cut. *IEEE transactions on pattern analysis and machine intelligence* **2023**, *45* (12), 15790–15801.

(38) Haque, A.; Rouleau, C. M.; Vasudevan, R. K.; Harris, S. B. An Open-Source Hardware and Software Toolkit to Enable Agentic RHEED-Guided Thin-Film Synthesis. *arXiv preprint arXiv:2609.15922* **2026**.

(39) Li, S.; Lin, Y.-C.; Liu, X.-Y.; et al. Wafer-scale and deterministic patterned growth of monolayer MoS2 via vapor–liquid–solid method. *Nanoscale* **2019**, *11* (34), 16122–16129.

(40) Lei, J.; Xie, Y.; Kutana, A.; Bets, K. V.; Yakobson, B. I. Salt-assisted $MoS_2$ growth: molecular mechanisms from the first principles. *Journal of the American Chemical Society* **2022**, *144* (16), 7497–7503.

(41) Pecquenard, B.; Lecacheux, H.; Livage, J.; Julien, C. Orthorhombic $WO_3$ formed via a Ti-stabilized $WO_3 \cdot 1/3H_2O$ phase. *Journal of Solid State Chemistry* **1998**, *135* (1), 159–168.

(42) Xu, L.; Yin, M.-L.; Liu, S. $Ag_x@WO_3$ core-shell nanostructure for LSP enhanced chemical sensors. *Scientific reports* **2014**, *4* (1), 6745.

(43) Yoon, H.; Mali, M. G.; Kim, M.-w.; Al-Deyab, S. S.; Yoon, S. S. Electrostatic spray deposition of transparent tungsten oxide thin-film photoanodes for solar water splitting. *Catalysis Today* **2016**, *260*, 89–94.

(44) Wang, J.; You, J.; Sobol, A.; et al. In-situ high temperature Raman spectroscopic study on the structural evolution of $Na_2W_2O_7$ from the crystalline to molten states. *Journal of Raman Spectroscopy* **2017**, *48* (2), 298–304.

(45) Bala, A.; Sritharan, M.; Liu, N.; et al. Active pixel image sensor array for dual vision using large-area bilayer $WS_2$. *InfoMat* **2024**, *6* (4), e12513.

# Supplemental Information for:

# An agentic CVD platform for human–AI collaborative investigation of 2D material growth

*Anamika Sen[1], Daniel T. Yimam[1], Asraful Haque[1], Arindam Bala[1], Austin C. Houston[1], Alexander A. Puretzky[1], Christopher M. Rouleau[1], Ivan Vlassiouk[1], Kai Xiao[1*], Sumner B. Harris[1*]*

2. Center for Nanophase Materials Sciences, Oak Ridge National Laboratory, Oak Ridge, Tennessee 37831, United States.

*Correspondence should be addressed to: harrissb@ornl.gov or xiaok@ornl.gov

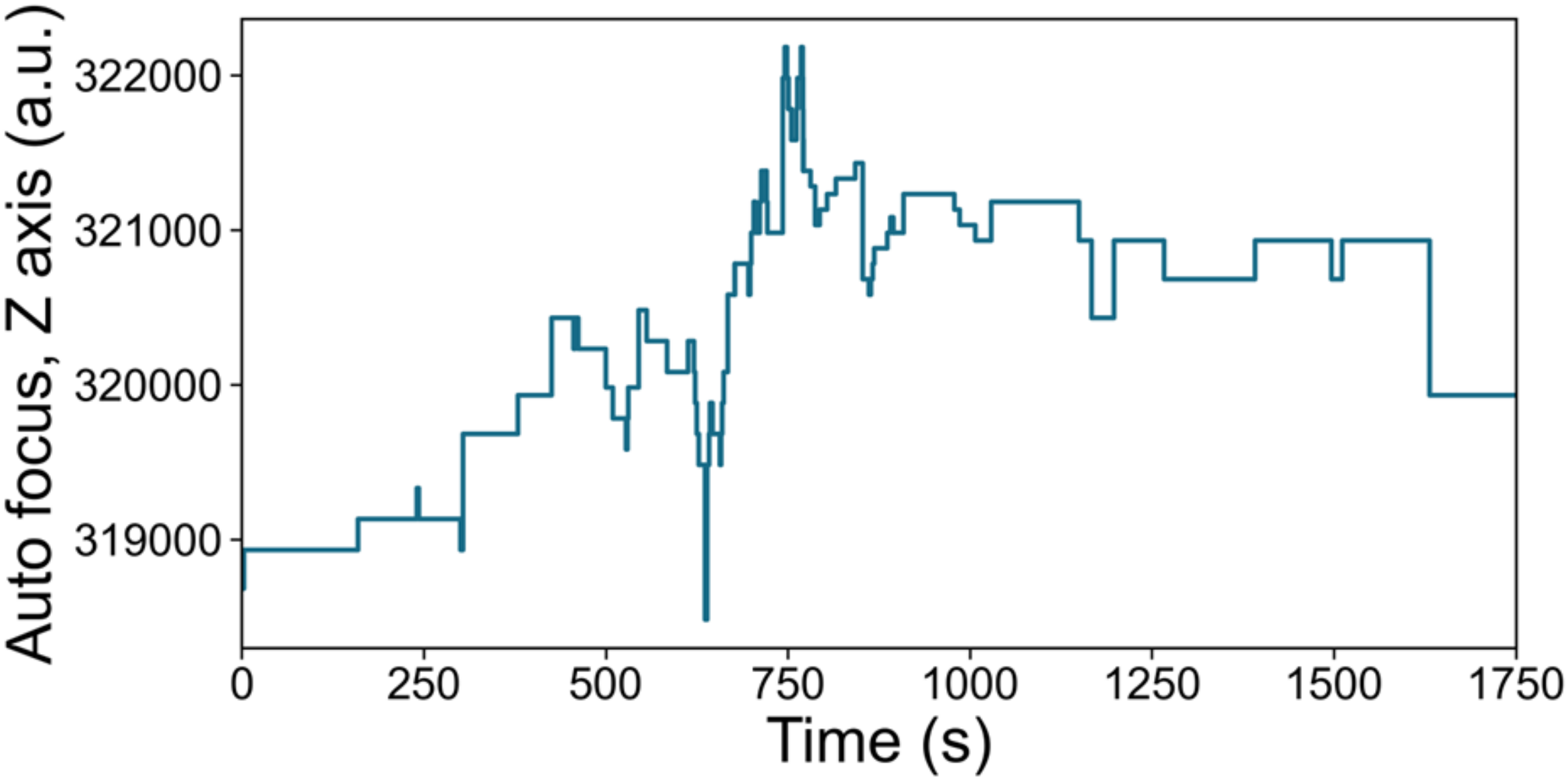

**Figure S1.** Autofocus z-axis position recorded during *in situ* CVD growth experiment. The stepper motor position of the z-axis position is automatically adjusted to account for thermal drift of the crucible. Typically, this manifests and an increase in z-axis position which suggests the crucible supports are flexing downwards within the CVD tube at high temperatures.

# Supplemental Note S1. Human-AI agent interaction to develop segmentation workflow.

The following human-agent interaction was exported from ChatGPT/Codex. It is unedited except to remove local file paths and personally identifying information. As such, the user language is informal.

Messages prior to this point were related to extracting the desired video frames and are omitted.

## 205. Assistant *August 30, 2026 at 4:16:39 PM EDT*

Done. I increased the scale-bar font and made the bar thicker.

Preview:

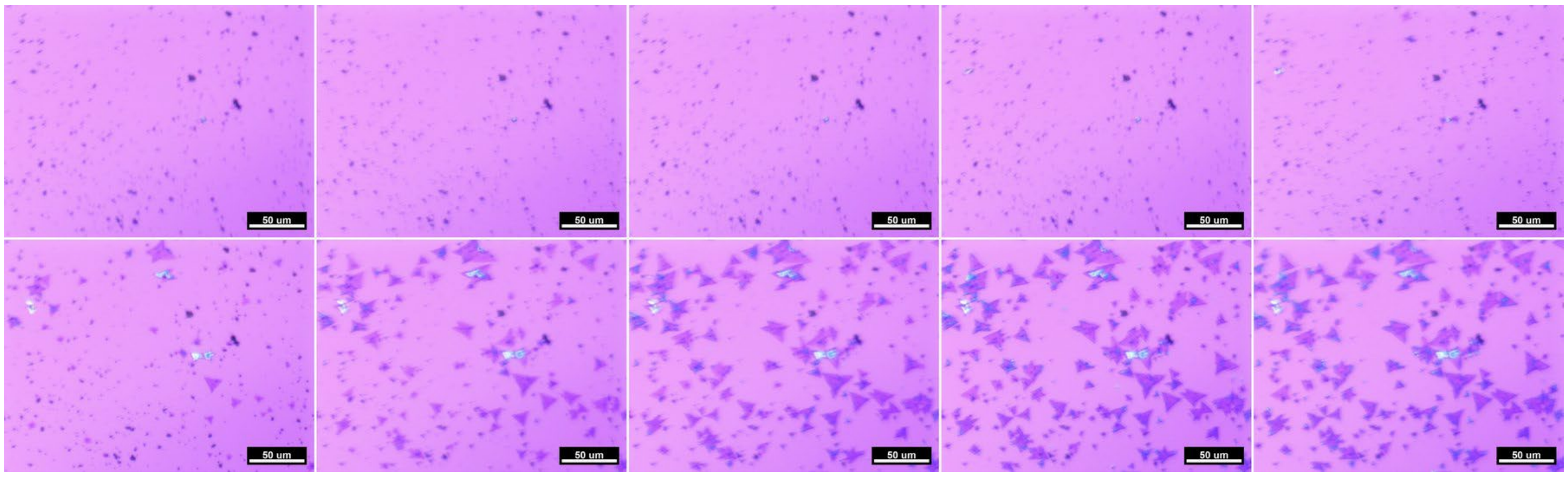

## 206. User *August 30, 2026 at 4:18:31 PM EDT*

Now tell me what other information I can get from the video. From 960 to 1030 sec time. This is a WS2 growth video

## 207. Assistant *August 30, 2026 at 4:18:40 PM EDT*

From the WS2 growth video segment **960-1030 s**, you can extract several useful things beyond just frames:

1. **Nucleation onset time**
 Identify when the first visible WS2 nuclei/grains appear.

2. **Grain growth rate**
 Track grain size vs time, for example:
 `area`, `diameter`, or `edge length` in um or $um^2$.

3. **Lateral growth velocity**
 If grains are triangular/hexagonal, measure edge expansion:
 `um/s` or `um/min`.

4. **Grain density**
 Count how many grains/nuclei appear per field of view area:
 `grains/$mm^2$` or `grains/$um^2$`.

5. **Coverage fraction**
 Measure how much of the image becomes covered by WS2 over time.

6. **Shape evolution**
 Check whether grains remain triangular, become truncated, merge, or develop irregular edges.

7. **Coalescence time**
 Determine when nearby grains touch or merge.

8. **Optical contrast change**
 Track brightness/color intensity over time, which can sometimes indicate film formation or thickness changes.

9. **Temperature-correlated growth**
 Match each frame to Z2 actual temperature and ask:
 when does visible growth begin, accelerate, or stop?

10. **Best growth window**
 From your segment, likely useful comparisons are:
 - `960-966 s`: ramping toward 850 C
 - `996-1024 s`: near-stable 850 C
 - `1024-1030 s`: setpoint starts changing away from 850 C

For your current data, the most valuable next analysis would be: **track one or more visible grains and calculate growth rate in um/s using the 9.1631 px/um scale.**

## 208. User *August 30, 2026 at 4:19:40 PM EDT*

You have the area per pixel, now calculate items 2, 3, 4, and 5,

## 209. Assistant *August 30, 2026 at 4:19:48 PM EDT*

I can calculate those, but I need to be careful: this becomes image segmentation, so the numbers depend on what pixels we classify as WS2 grain versus background. I’ll inspect the clean frames first, then I’ll run a threshold-based measurement across the 960-1030 s window and report the assumptions clearly.

## 210. Assistant *August 30, 2026 at 4:20:02 PM EDT*

The frames do show visible triangular WS2 domains later in the window, but also dark specks and contrast changes. I’ll calculate the metrics using a reproducible color/contrast segmentation and save mask overlays so you can judge whether the measured “grain” pixels match what you see.

## 211. Assistant *August 30, 2026 at 4:20:13 PM EDT*

I’ll use the original-resolution video frames for measurements, not the downsampled preview images. The pixel area from `9.1631 px/um` is about `0.01191 um^2/pixel`, and the field of view is about `79, 061 um^2`.

## 212. Assistant *August 30, 2026 at 4:21:13 PM EDT*

The analysis script is ready. It will output a metrics CSV, a summary text file, a plot of area/density/coverage/growth estimates, and overlay masks so we can see what the algorithm counted as grains.

## 213. Assistant *August 30, 2026 at 4:21:40 PM EDT*

The first pass is complete. I’m checking the segmentation overlay visually now, because these calculations are only meaningful if the highlighted mask matches the real WS2 domains reasonably well.

## 214. Assistant *August 30, 2026 at 4:21:45 PM EDT*

The overlay looks usable for estimating coverage and domain growth: it captures the purple triangular domains, though it also includes some small dark specks. I’ll package the metrics outputs now.

## 215. Assistant *August 30, 2026 at 4:21:57 PM EDT*

I calculated the growth metrics for **960-1030 s** using `9.1631 px/um`.

Main results:

- **Growth rate by segmented area:** `180.5 um^2/s`
- **Estimated lateral growth velocity:** `0.1006 um/s` = `6.03 um/min`
- **Grain density:** from `1516` to `2483 grains/mm^2`
- **Coverage:** from `3.06%` to `21.06%`

- **Pixel area:** `0.01191 um^2/pixel`
- **Field of view area:** `60013 um^2` = `0.0600 mm^2`

Segmentation check:

Important note: this is an automated segmentation estimate. It captures the visible triangular WS2 domains reasonably, but may include some dark specks, so density is approximate. Coverage and area trend are more reliable than exact grain count.

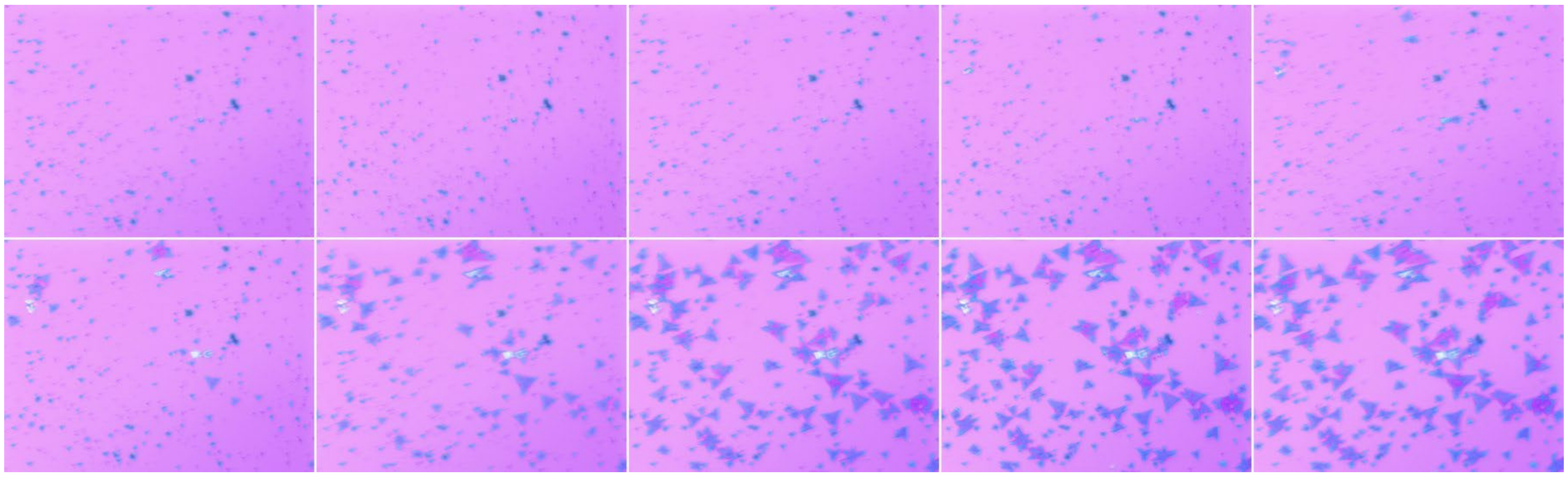

## 216. User *August 30, 2026 at 4:24:00 PM EDT*

Give me grain growth rate, grain density, area coverage fraction, growth velocity in different figures, also I want to plot using Python code, so give me code too and CSV file

## 217. Assistant *August 30, 2026 at 4:24:08 PM EDT*

I’ll split the metrics into separate figures: grain growth rate/area, grain density, coverage fraction, and growth velocity. I’ll also put a reusable Python plotting script and the CSV in the outputs folder so you can run or modify it yourself.

## 218. Assistant *August 30, 2026 at 4:24:28 PM EDT*

I added the reusable plotting code. Now I’m copying the metrics CSV beside it, running the script, and packaging all the plots/code/data together.

## 219. Assistant *August 30, 2026 at 4:24:42 PM EDT*

Done. I made separate figures for:

- Grain growth area
- Grain density
- Area coverage fraction
- Growth velocity proxy
- Python plotting code
- CSV data file

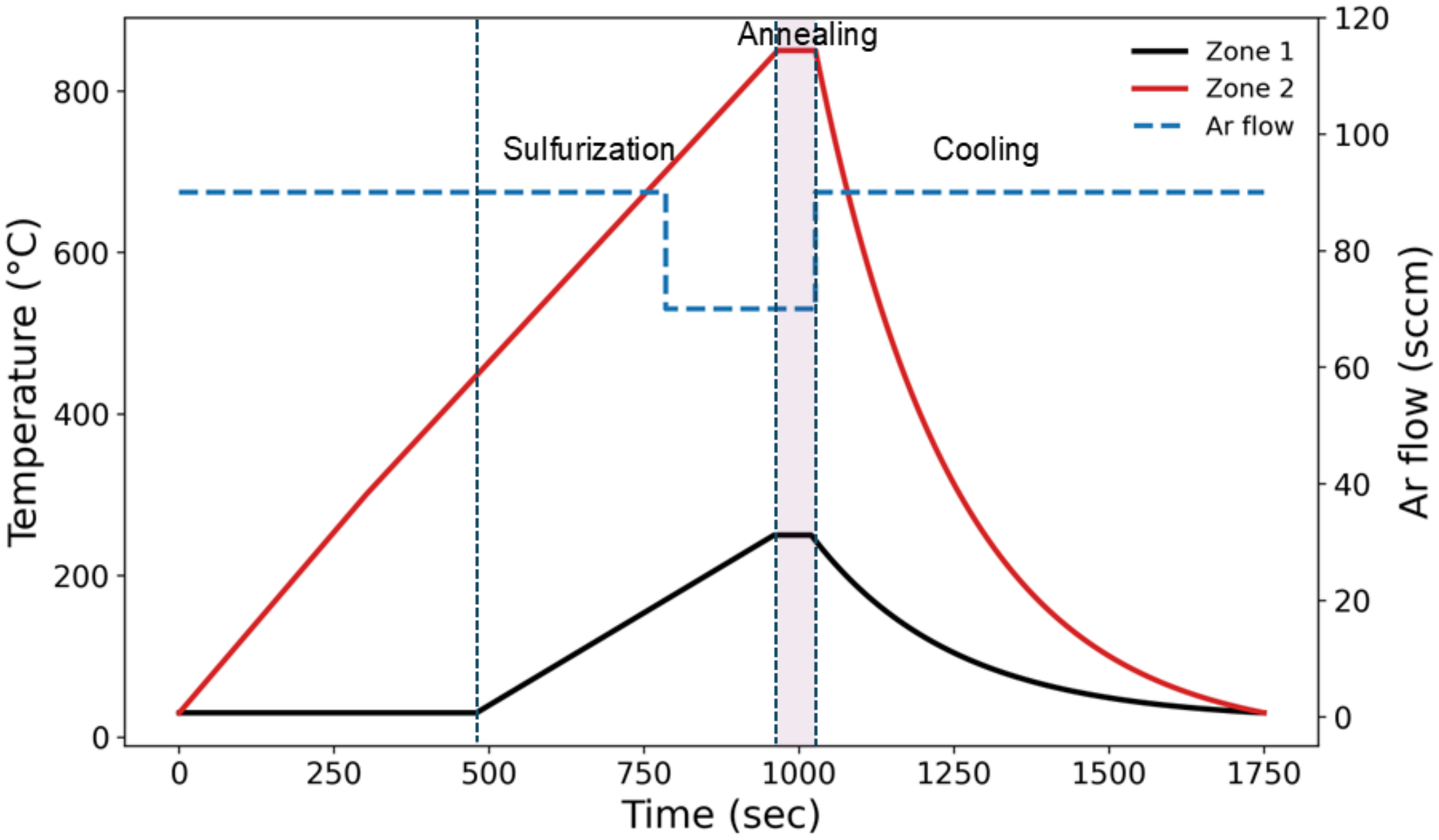

**Figure S2.** Temperature vs time for $WS_2$ growth used in Figure 3.

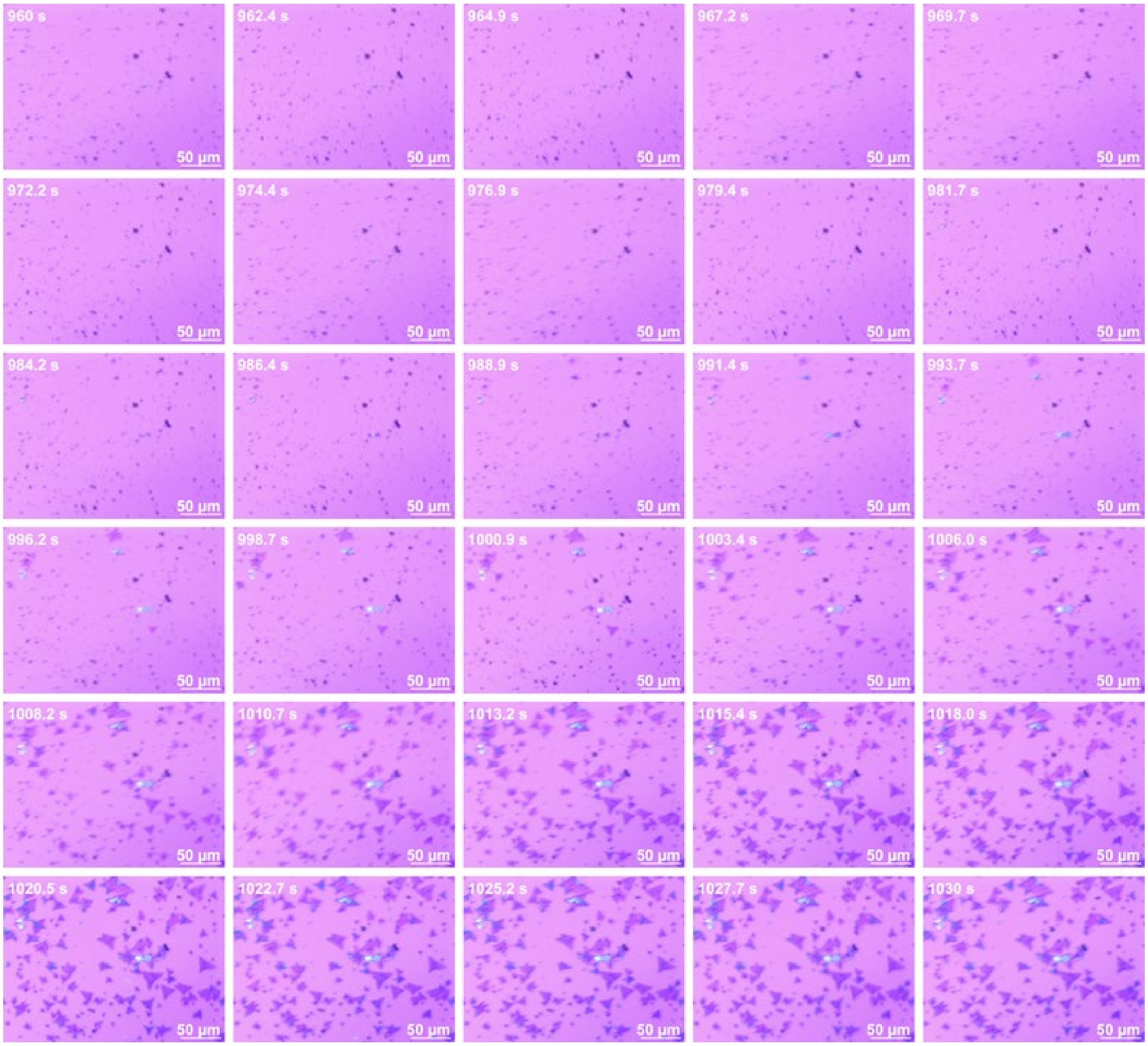

**Figure S3.** Raw optical micrographs are used for training-free segmentation analysis.

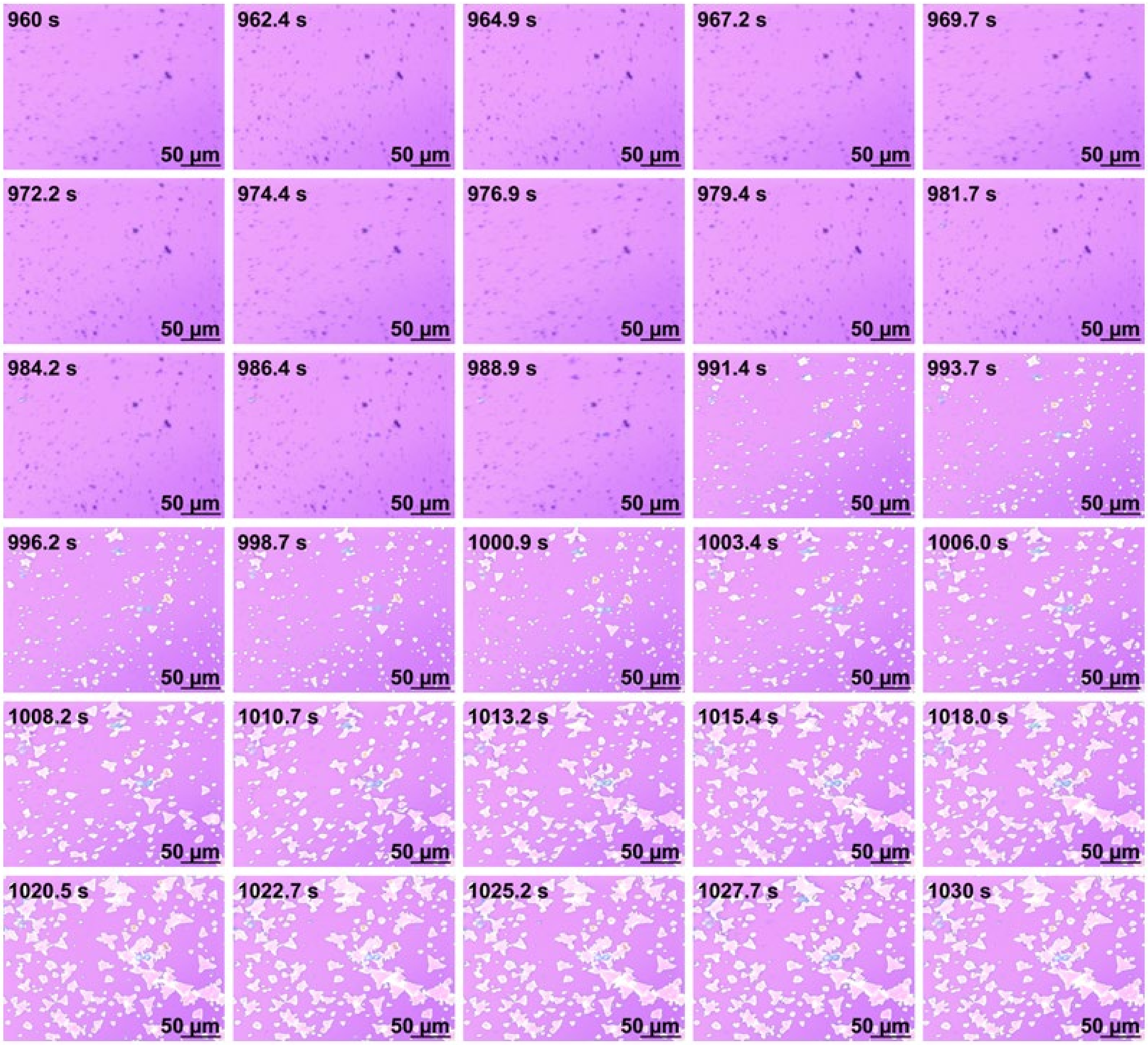

**Figure S4.** Segmented masks corresponding to raw optical micrographs in Figure S3.

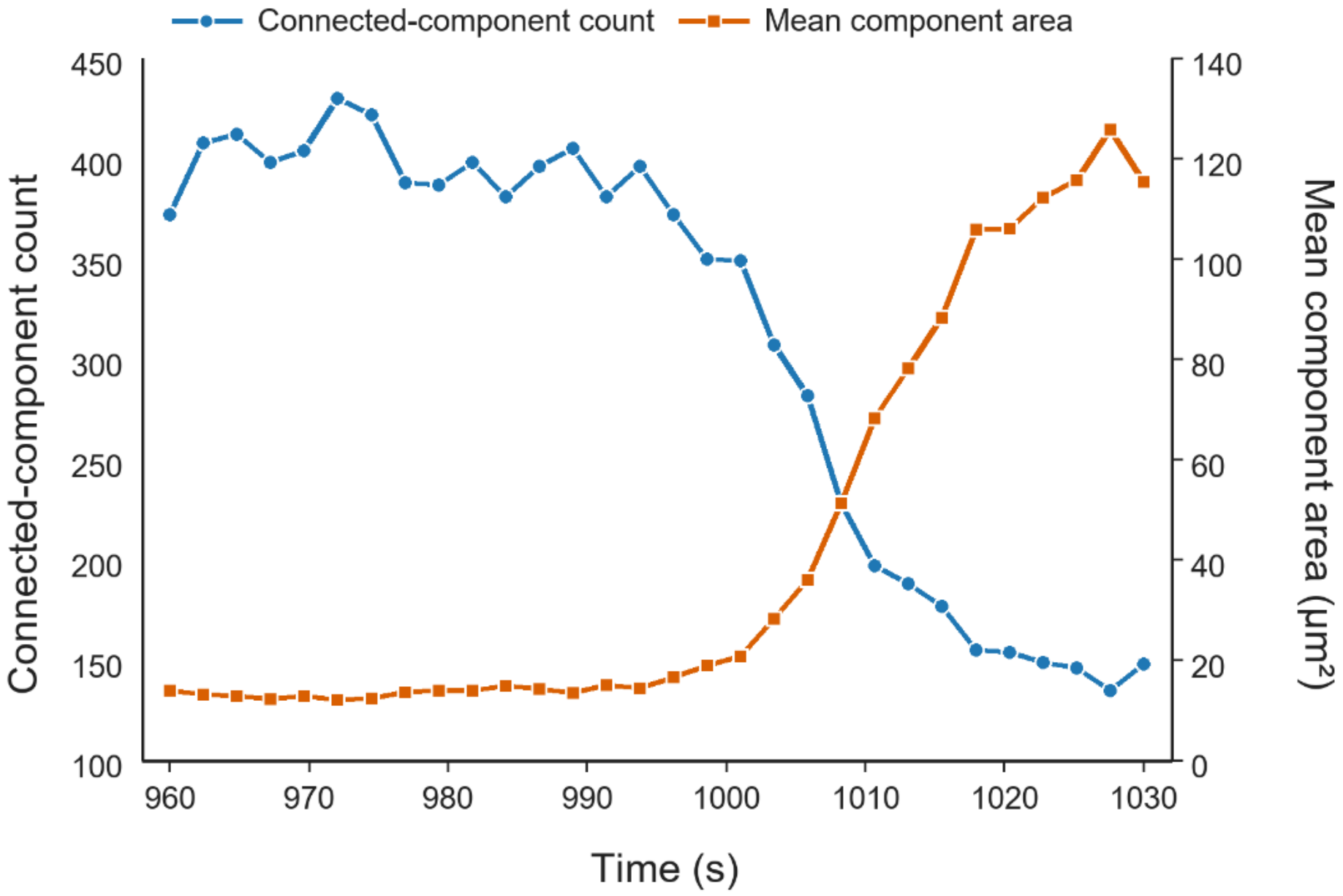

**Figure S5.** Number of connected components and component area vs time from the agentic segmentation analysis indicates that many small particles convert into few large particles.

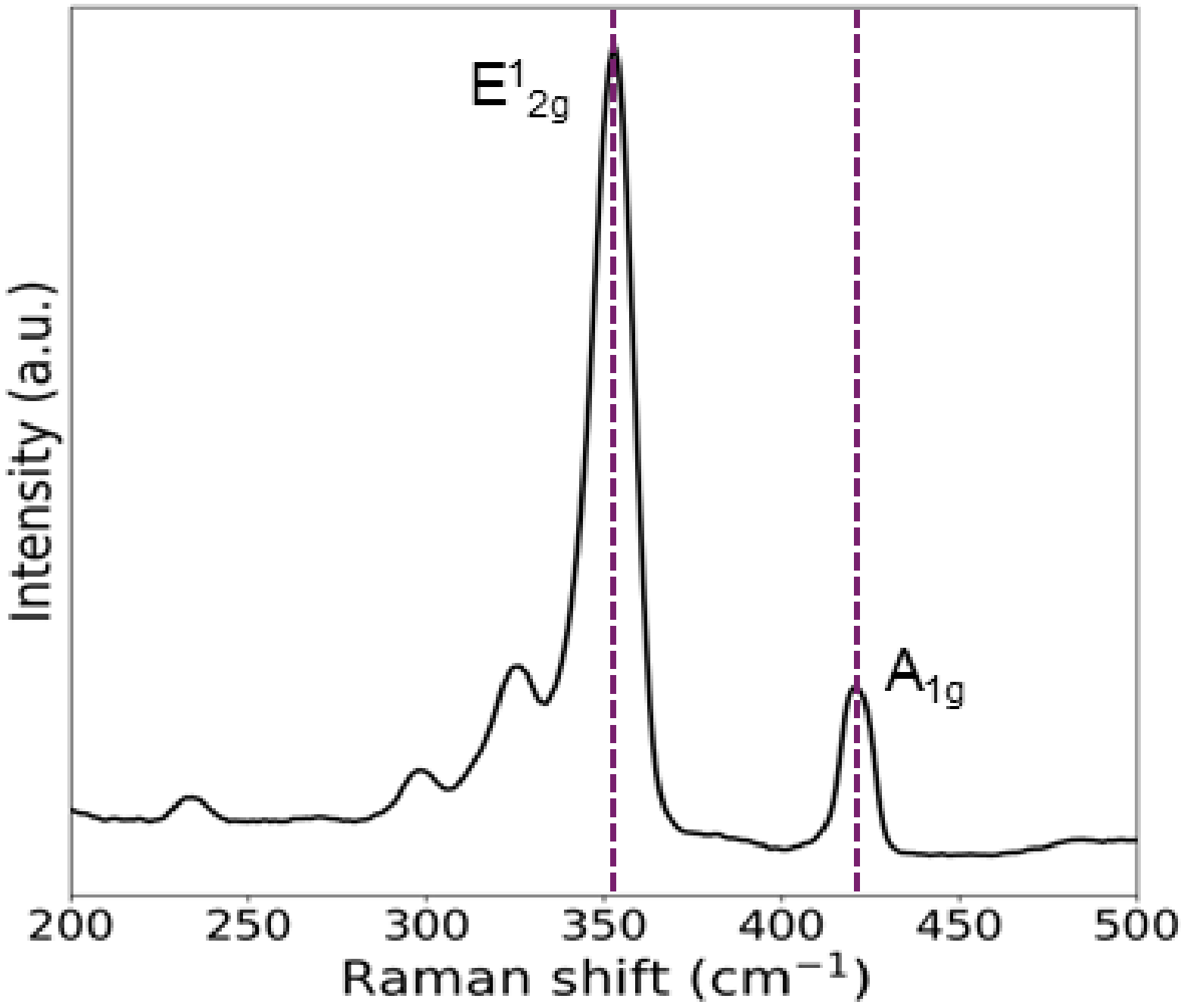

**Figure S6.** *Ex situ* Raman of representative $WS_2$ monolayer from the growth experiment in Figure 3.

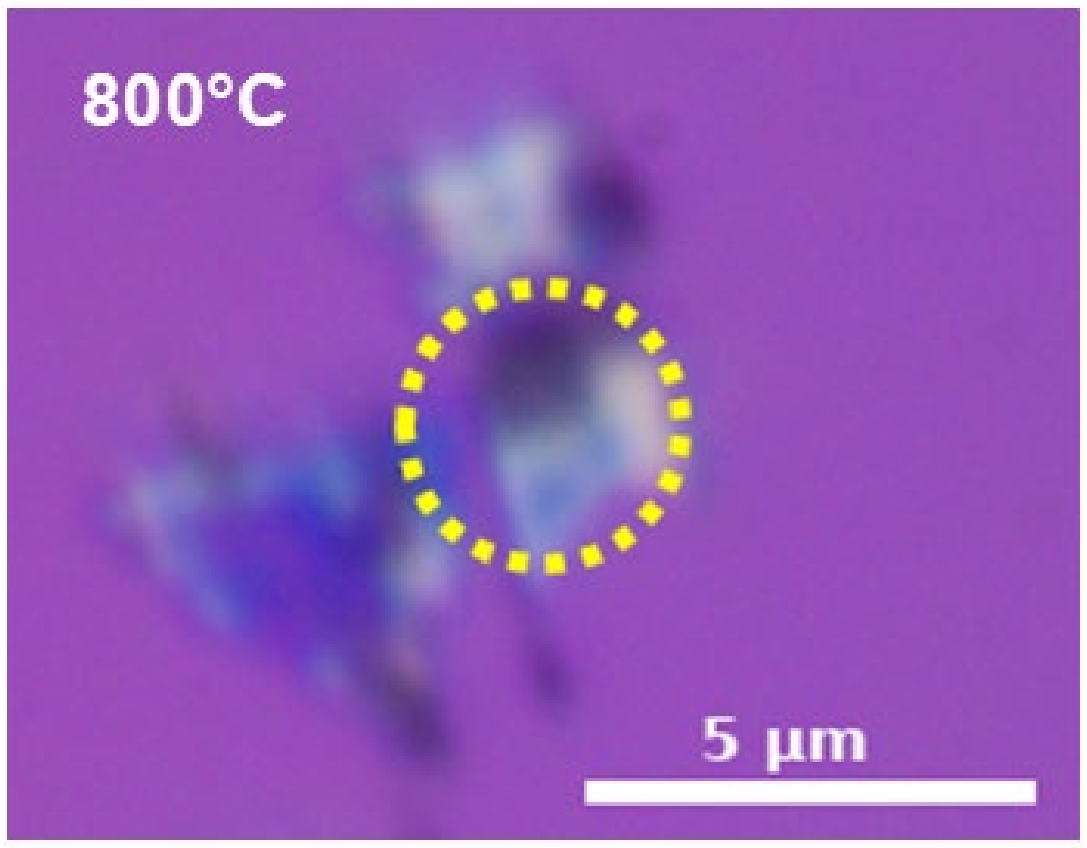

**Figure S7.** Optical micrograph collected after sulfur exposure at 800 °C, showing residual precursor material together with newly formed $WS_2$ flakes. The yellow dashed circle marks the Raman-probed region.

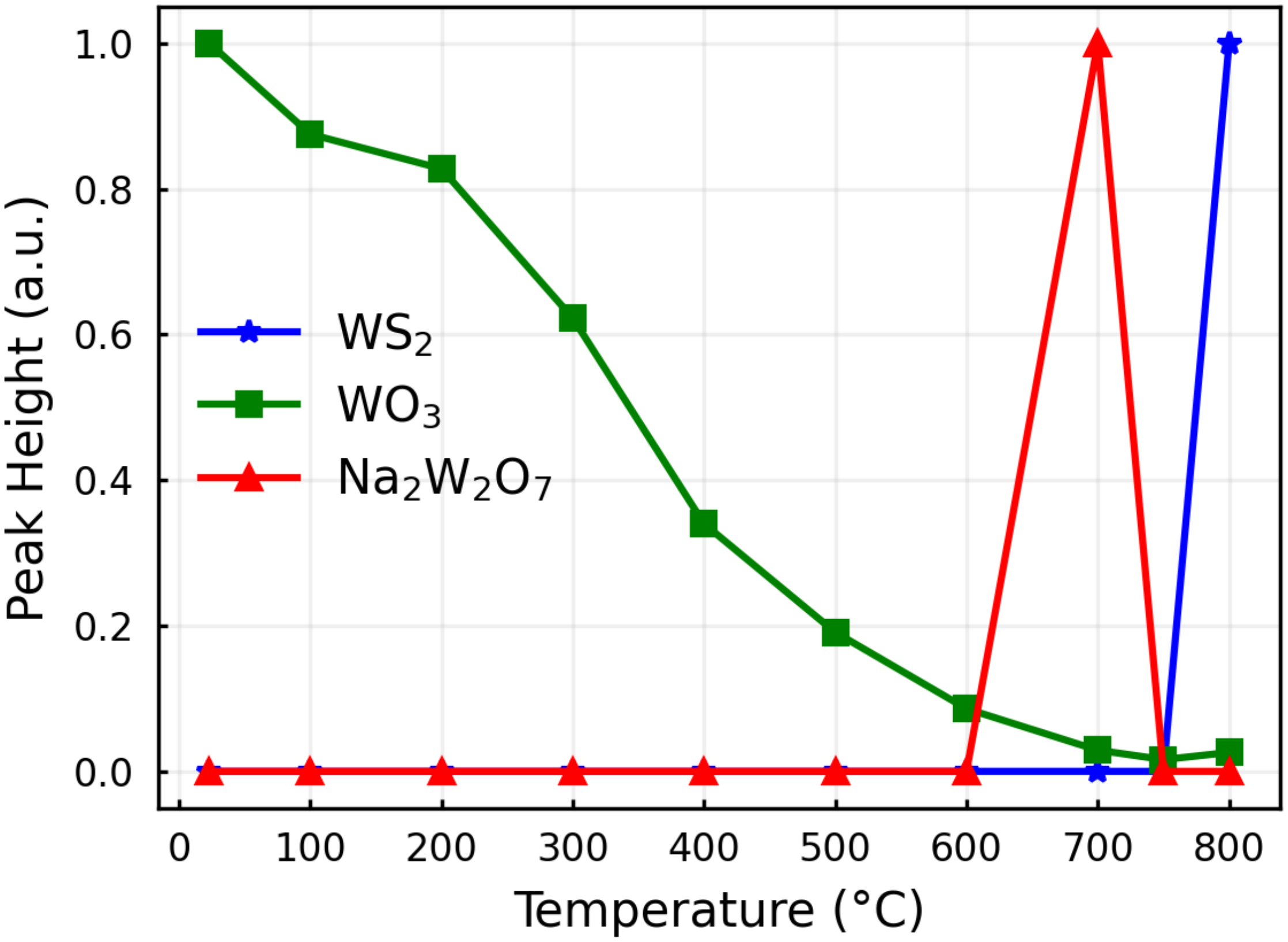

**Figure S8.** Temperature-dependent evolution of normalized Raman peak intensities associated with $WO_3$, $Na_2W_2O_7$, and $WS_2$ during salt-assisted $WS_2$ growth. The progressive decrease of the $WO_3$ signal, transient appearance of the $Na_2W_2O_7$-related mode near 700 °C, and subsequent emergence of $WS_2$ Raman features at 800 °C illustrate the precursor-to-intermediate-to-product transformation observed by in situ Raman spectroscopy.